\pdfoutput=1
\pdftrailerid{}
\documentclass[
  aps,
  reprint,
  superscriptaddress,
  amsmath,
  amssymb
]{revtex4-2}

\usepackage{tikz-cd}
\usepackage{graphicx}
\usepackage{float}
\usepackage{dcolumn}
\usepackage[section]{placeins}
\usepackage[hidelinks,pdfcreator={}]{hyperref}
\usepackage{algorithm}
\usepackage{algpseudocode}
\usepackage{xcolor}

\newcommand{\smref}[1]{\ref{#1}}

\begin{document}

\title{Recurrence-free quantum reservoir computing for time-series forecasting of chaotic dynamics from partial differential equations}
\author{Adrien Venot Marco}
\affiliation{Department of Aeronautics, Imperial College London, Exhibition Road, London SW7 2BX, United Kingdom}
\author{Osama Ahmed}
\affiliation{Department of Aeronautics, Imperial College London, Exhibition Road, London SW7 2BX, United Kingdom}
\affiliation{Qronon Ltd, Office 5.05, 1 Whittington Avenue, London EC3V 1LE, United Kingdom}
\author{Luca Magri}
\email[Corresponding author: ]{l.magri@imperial.ac.uk}
\affiliation{Department of Aeronautics, Imperial College London, Exhibition Road, London SW7 2BX, United Kingdom}

\begin{abstract}
Small errors in the initial condition limit how long chaotic flows can be forecast. Recurrence-free quantum reservoir
computers (RF-QRCs) learn low-dimensional chaotic dynamics and their invariant properties from data with few qubits.
However, the number of rotations that encode the input in the quantum circuit grows with the dimension of the system. In
this paper, we introduce the convolutional autoencoded recurrence-free quantum reservoir computer (CAE-RFQRC) to
forecast high-dimensional chaotic dynamics. The CAE-RFQRC nonlinearly compresses the field onto a low-dimensional
latent space with a convolutional autoencoder, propagates the latent state in time with an RF-QRC, and decodes the
forecast. We test the CAE-RFQRC on the
Kuramoto--Sivashinsky equation, simulating the quantum circuits exactly, without sampling noise. First, the
autoencoder compresses the field from 512 degrees of freedom to 8 or 10 latent variables, which preserve the
Kaplan--Yorke dimension of the attractor. Second, with these latent spaces, the time-accurate forecast in closed loop lengthens as
qubits are added, up to approximately 5 Lyapunov times on average with 13 qubits. Third, the RF-QRCs reproduce the
long-term statistics and the invariant properties: for each latent space, the leading Lyapunov exponent
averaged over the RF-QRCs with the two largest numbers of qubits is within approximately 1\% of that of the reference solution,
and the Kaplan--Yorke dimension within 0.5\%. Even with $10^7$ measurements per time step, one RF-QRC trained on exact probabilities
loses accuracy within a fraction of a Lyapunov time. This work opens opportunities for forecasting high-dimensional
chaotic systems, and inferring their invariant properties, with RF-QRCs of few qubits.
\end{abstract}

\maketitle

\section{Introduction}
\label{introduction}

Chaotic systems are deterministic, but infinitesimal errors in the initial condition grow exponentially in time, which
limits the time over which the state can be predicted~\cite{lorenz1963deterministic,boffetta2002predictability}. Chaos
occurs in turbulent flows~\cite{frisch1995turbulence}, in the atmosphere~\cite{lorenz1963deterministic}, and in the
thermoacoustic oscillations of combustors~\cite{huhn2020stability}. Chaos also occurs beyond fluid mechanics, for
example, in the Solar System~\cite{laskar1989numerical}, and its signatures appear in quantum systems whose classical
limit is chaotic~\cite{haake2018quantum}. In this paper, we are interested in predicting the evolution of a chaotic
system from a given initial condition with a quantum machine learning approach.

There are two main approaches to predict chaotic dynamics. On the one hand, we can solve the governing equations
numerically. In multiscale systems, such as turbulent flows, resolving all the spatial and temporal scales is
computationally expensive~\cite{vlachas2022multiscale}, which motivates the development of quantum algorithms for
nonlinear differential equations~\cite{tennie2025quantum}. On the other hand, we can learn the dynamics from
data~\cite{brunton2020machine}. In this paper, we learn the dynamics from data.

Learning chaotic dynamics from data is a time-series forecasting problem. A model learns a map from the past states to
the next state. When the prediction is fed back as the next input, the model forecasts autonomously, i.e., in closed
loop. A data-driven model of a chaotic system is accurate when it (i) forecasts the dynamics in closed loop over a
relatively long time, (ii) predicts the long-term statistics, and (iii) infers the invariant properties of the
attractor, such as the Lyapunov spectrum and the Kaplan--Yorke
dimension~\cite{magri2024prediction,margazoglou2023stability,ozalp2023reconstruction,ozalp2025stability,ahmed2025robust}.

Classical machine learning offers several architectures for time-series forecasting, which differ in how they process
the past states. Recurrent neural networks store the memory of the past inputs in a hidden state, which is updated at
every time step~\cite{lecun2015deep}. The training of recurrent neural networks, however, is hindered by gradients that
vanish as they are propagated back in time~\cite{hochreiter1997long,lecun2015deep}. Gated recurrent networks, such as
the long short-term memory network~\cite{hochreiter1997long} and the gated recurrent unit~\cite{cho2014learning},
mitigate this problem by regulating the flow of information through the hidden state, and long short-term memory
networks have been employed to forecast high-dimensional chaotic systems~\cite{vlachas2018data}. Transformers replace
recurrence with an attention mechanism, which relates the elements of a sequence to each
other~\cite{vaswani2017attention}, and have been applied to global weather forecasting~\cite{bi2023accurate} and to the
reduced-order modelling of fluid flows~\cite{soleraRico2024beta}. In these architectures, however, the weights are
typically trained by backpropagation~\cite{lecun2015deep,vlachas2020backpropagation}.

Reservoir computers, such as echo state networks, bypass the need for backpropagation: they are recurrent neural
networks in which the recurrent weights are random and fixed, and only a linear readout is
trained~\cite{jaeger2004harnessing,lukosevicius2009reservoir}. The reservoir computer is principled, because it is
justified by the theory of synchronization of chaotic
systems~\cite{pecora1990synchronization,pecora2015synchronization,ahmed2025robust}: the reservoir is a response system,
which is driven by the data~\cite{pecora1991driving,lu2018attractor}. Generalized synchronization theory provides the
conditions under which the reservoir synchronizes with the data~\cite{lu2018attractor,ahmed2025robust}. Reservoir
computers have been employed to forecast spatiotemporal chaos~\cite{pathak2018model,vlachas2020backpropagation}, infer
Lyapunov exponents~\cite{pathak2017using,margazoglou2023stability,ozalp2023reconstruction} and predict extreme events
in chaotic flows~\cite{doan2020physics,racca2021robust,racca2022data}. However, reservoir computers require high-dimensional
reservoir states, whose dimension increases with the dimension and the nonlinearity of the physical
system~\cite{ahmed2024prediction}. For example, classical reservoirs with thousands of neurons have been employed for
low-order models of convection~\cite{pfeffer2022hybrid}. The memory of classical computers limits the size of the
reservoir~\cite{ahmed2024prediction}.

Quantum computers offer exponentially advantageous representations of states through Hilbert spaces, which practically
means that we can represent high-dimensional states with only a few qubits: each additional qubit doubles the dimension
of the quantum state space~\cite{nielsen2010quantum}. Quantum machine learning aims to exploit this
property~\cite{biamonte2017quantum}, but current quantum computers have a limited number of noisy
qubits~\cite{preskill2018quantum}. In quantum reservoir computing, a quantum system encodes the input and evolves with
fixed parameters, and a linear readout maps the measurements to the
prediction~\cite{fujii2017harnessing,mujal2021opportunities}. Because the quantum circuit is not trained, quantum
reservoir computers do not require the optimization of circuit parameters on landscapes with exponentially small
gradients, which are known as barren plateaus~\cite{mcclean2018barren,ahmed2025robust}. The entanglement of the qubits
provides a rich nonlinear map of the input~\cite{pfeffer2022hybrid,ahmed2025robust}. Quantum reservoir computers are
among the first quantum machine learning methods that forecast chaotic dynamics in prototypical
systems~\cite{tran2020higher,pfeffer2022hybrid,ahmed2024prediction}. For example, for Lorenz-type models of convection
with 3 and 8 degrees of freedom, Pfeffer \textit{et al.}~\cite{pfeffer2022hybrid} obtained comparable forecasts with a
few entangled qubits and with classical reservoirs of thousands of neurons.

In this paper, we focus on the recurrence-free quantum reservoir computer (RF-QRC) of Ahmed
\textit{et al.}~\cite{ahmed2024prediction} for four reasons. First, the RF-QRC removes the recurrent connections from
the quantum circuit. The circuit encodes only the current input, and a classical leaky integration of the reservoir
state keeps the memory of the past inputs~\cite{ahmed2024prediction,ahmed2025optimal}. Therefore, the circuit does not
encode the previous reservoir state, whose dimension grows exponentially with the number of qubits. In the recurrent
quantum reservoir computer of Ahmed \textit{et al.}~\cite{ahmed2024prediction}, encoding this state back in the circuit
at every time step makes the depth of the circuit grow exponentially with the number of qubits. Compared with this recurrent design, the RF-QRC is scalable and efficient, which makes
parametric studies computationally less demanding~\cite{ahmed2025robust}. With the
RF-QRC, Ahmed \textit{et al.}~\cite{ahmed2024prediction} forecast the Lorenz-63 and Lorenz-96 systems, and the extreme
events of a model of a turbulent shear flow. For the higher-dimensional systems, the RF-QRC required smaller reservoirs
than classical reservoir computers for the same predictability~\cite{ahmed2024prediction}. Second, in the RF-QRC, the
noise of a finite number of measurements does not propagate through the quantum circuit, because the circuit is driven
only by the input~\cite{ahmed2025optimal}. The noise degraded the RF-QRC less than the recurrent quantum
reservoir computer, and, during training, the activations can be generated on several quantum processors in
parallel~\cite{ahmed2025optimal}. In closed loop, however, the noise enters the next input through the prediction.
Third, the RF-QRC fulfils, by design, the echo state property for every leak rate, i.e., the reservoir state becomes
independent of its initial condition as the reservoir is driven by the data. Ahmed
\textit{et al.}~\cite{ahmed2025robust} connected the echo state property to the generalized synchronization of the
reservoir with the data, and proposed it as a criterion of robustness. Fourth, the RF-QRC learns the invariant
properties of chaotic attractors: Ahmed \textit{et al.}~\cite{ahmed2025robust} recovered, with the RF-QRC, the
Lyapunov spectrum and the Kaplan--Yorke dimension of the Lorenz-63 system and of the Lorenz-96 system with up to 20
degrees of freedom.

However, the RF-QRC and quantum reservoir computers in general have been applied mostly to low- and mid-dimensional
systems, such as the systems with 3 to 20 degrees of freedom of
Refs.~\cite{pfeffer2022hybrid,ahmed2024prediction,ahmed2025robust}. A discretized partial differential equation has
many more state variables than qubits. In the quantum encoding of this paper, each input component enters two rotations
(Sec.~\ref{sec:details-circuits}), so a Kuramoto--Sivashinsky state with 512 grid points would require 1024 input
rotations. Encoding the discretized state directly is therefore not computationally ideal.

Few quantum machine learning works have learned the dynamics of partial differential equations from data. Several
employed recurrent quantum reservoirs, which provide the memory in different ways, for example, through the dynamics of
the quantum system~\cite{tran2020higher,connerty2026leveraging,connerty2026realizing}, through the feedback of
measured signals between quantum reservoirs~\cite{tran2020higher}, or by loading measured probabilities back on the
circuit~\cite{pfeffer2023reduced}. Tran and
Nakajima~\cite{tran2020higher} divided the Kuramoto--Sivashinsky domain into 32 groups of two grid points. Each group
had a higher-order reservoir comprising ten quantum reservoirs, and the forecast was in closed loop. Other studies first
reduced the dimension of the state. Pfeffer \textit{et al.}~\cite{pfeffer2023reduced} reconstructed, in open loop, 13
of the 16 leading coefficients of the proper orthogonal decomposition of a two-dimensional turbulent convection flow
from the three leading coefficients. Bhatia \textit{et al.}~\cite{bhatia2026quantum} forecast the coefficients of the
proper orthogonal decomposition of the Kuramoto--Sivashinsky equation in closed loop with a quantum reservoir computer
and a physics-informed corrector. Chen \textit{et al.}~\cite{chen2025quantum} combined variational quantum recurrent
networks, whose circuits are trained, with an encoder and a decoder for reaction--diffusion systems and Burgers'
equation. Connerty \textit{et al.}~\cite{connerty2026leveraging} compressed the 128-dimensional Kuramoto--Sivashinsky
state to four latent variables, fitted a readout for each forecast horizon from one to 20 steps, and decoded the
predictions. In a separate study, Connerty \textit{et al.}~\cite{connerty2026realizing} employed a recurrent quantum
reservoir in the latent space of an autoencoder, and forecast a cylinder flow and a reaction--diffusion system in
closed loop over ten time steps on quantum hardware. None of these studies, however, assessed whether an RF-QRC,
applied to a chaotic partial differential equation, (i) forecasts the dynamics time-accurately in closed loop, (ii)
predicts the long-term statistics, and (iii) infers the invariant properties of the attractor, in particular, the
Lyapunov spectrum and the Kaplan--Yorke dimension. The overarching objective of this paper is to extend the RF-QRC to high-dimensional chaotic systems, such
as those governed by partial differential equations, and to assess the accuracy of its time-accurate forecast, of its
long-term statistics and of the invariant properties of the attractor that it infers.

To achieve this objective, we build on the strategy of Racca \textit{et al.}~\cite{racca2023predicting} and Özalp
\textit{et al.}~\cite{ozalp2026realtime}, which divides the problem into a spatial problem and a temporal problem. First,
we compress the state onto a low-dimensional latent space with an autoencoder. Second, we learn the dynamics of the
latent variables with an RF-QRC, which propagates the latent state in time. Third, we decode the forecast latent state to
obtain the physical state. Racca \textit{et al.}~\cite{racca2023predicting}, Özalp and Magri~\cite{ozalp2025stability}
and Özalp \textit{et al.}~\cite{ozalp2026realtime} propagated the latent state with a classical echo state network,
also on the Kuramoto--Sivashinsky equation~\cite{ozalp2025stability,ozalp2026realtime}.

Autoencoders are neural networks that compress the data onto a low-dimensional latent space and reconstruct the data
from it~\cite{hinton2006reducing}. In fluid mechanics, autoencoders decompose flow fields into nonlinear modes~\cite{murata2020nonlinear}, and extract
orthogonal and parsimonious modes from turbulent flows~\cite{eivazi2022towards}. When combined with a model of the
temporal dynamics, autoencoders predict parametric spatiotemporal dynamics~\cite{xu2020multi}, discover and predict the
dynamics on the inertial manifold of the Kuramoto--Sivashinsky equation~\cite{linot2020deep}, learn the effective
dynamics of multiscale systems~\cite{vlachas2022multiscale}, and forecast chaotic and turbulent
flows~\cite{doan2021auto,racca2023predicting,soleraRico2024beta}. Özalp and Magri~\cite{ozalp2025stability}
recovered Lyapunov exponents and statistics of the angles between covariant Lyapunov vectors with models
that combined a convolutional autoencoder and an echo state network. Convolutional neural networks share their weights
across the spatial domain, which makes them suitable for spatially extended fields~\cite{lecun2015deep}. We therefore
employ a convolutional autoencoder for the spatial problem~\cite{murata2020nonlinear,racca2023predicting,ozalp2025stability}.

In this paper, we introduce the convolutional autoencoded recurrence-free quantum reservoir computer (CAE-RFQRC), in
which an RF-QRC replaces the echo state network. The CAE-RFQRC combines the nonlinear compression, the propagation and
the decoding so that the circuit encodes only the latent state. For a fixed
circuit architecture and latent dimension, the number of input rotations is independent of the number of grid points.

We test the CAE-RFQRC on a prototypical chaotic partial differential equation, the Kuramoto--Sivashinsky
equation~\cite{kuramoto1978diffusion,sivashinsky1977nonlinear}. Specifically, the paper has three objectives. First, we
assess how well the compression preserves the dynamics, which we measure with the leading Lyapunov exponents and the
Kaplan--Yorke dimension of the latent dynamics. Second, we quantify how the number of qubits, the latent dimension, the circuit, the input
scaling and the length of the training data affect the time-accurate forecast. Third, we assess whether the RF-QRC
predicts the long-term statistics and infers the invariant properties of the attractor, i.e., the Lyapunov spectrum and
the Kaplan--Yorke dimension.

The paper is organized as follows. Section~\ref{sec:method} describes the strategy and the performance metrics, and Sec.~\ref{sec:method-details} describes
the implementation. Section~\ref{sec:dec-results} presents the results on the Kuramoto--Sivashinsky equation. The paper
ends with conclusions in Sec.~\ref{sec:conclusions}. The appendices contain the numerical tests, the thresholds of the criteria
and the computation of the Lyapunov exponents in the latent space. The Supplemental Material (SM), which follows the references,
contains the details of the quantum circuits, of the long-term statistics and of the results.

\section{Methodology}
\label{sec:method}

In this section, we describe the idea of forecasting high-dimensional chaotic systems with a recurrence-free quantum
reservoir computer, RF-QRC (Sec.~\ref{sec:method-idea}), its three steps
(Secs.~\ref{sec:method-compress}--\ref{sec:method-decode}), and the performance metrics (Sec.~\ref{sec:method-metrics}).
The implementation is described in Sec.~\ref{sec:method-details}.

\subsection{Compress, propagate, decode}
\label{sec:method-idea}

We forecast a physical field by compressing it, propagating the compressed state in time, and decoding the forecast.
We consider a dissipative nonlinear dynamical system. After spatial discretization, the state,
$\mathbf{u}(t)\in\mathbb{R}^{N}$, evolves as
\begin{equation}
  \frac{\mathrm{d}\mathbf{u}}{\mathrm{d}t}=\mathbf{f}(\mathbf{u}),
  \label{eq:system}
\end{equation}
where $N$ is the number of grid points, and $\mathbf{f}$ is the smooth discretized operator, which encapsulates the boundary
conditions.

\begin{figure*}[t]
  \centering
  \includegraphics[width=\textwidth]{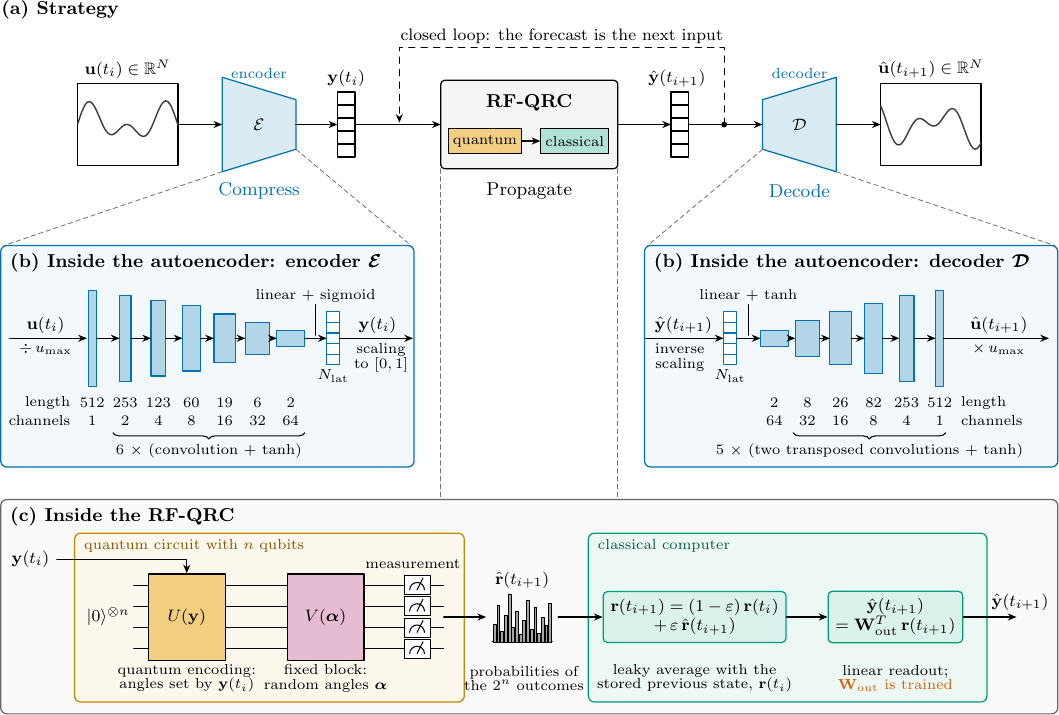}
  \caption{Compress, propagate, decode. (a) Strategy of the CAE-RFQRC. The encoder, $\mathcal{E}$, compresses the physical state,
  $\mathbf{u}(t_i)\in\mathbb{R}^{N}$, into the latent state, $\mathbf{y}(t_i)\in\mathbb{R}^{N_{\rm lat}}$, with
  $N_{\rm lat}\ll N$. The recurrence-free quantum reservoir computer (RF-QRC) forecasts the next latent state,
  $\hat{\mathbf{y}}(t_{i+1})$, and the decoder, $\mathcal{D}$, maps the forecast back to the physical state,
  $\hat{\mathbf{u}}(t_{i+1})$. In closed loop (dashed arrow), the forecast is the next input. The fields are
  illustrative. (b) Inside the autoencoder (blue): length and number of channels at the input and at the output of
  the convolutional layers (Secs.~\ref{sec:method-compress} and~\ref{sec:details-cae}, Table~\ref{tab:cae}).
  (c) Inside the RF-QRC: a quantum circuit (orange frame) encodes the latent state and is measured, and a classical
  computer (green frame) applies the leaky average and the linear readout, whose output matrix, $\mathbf{W}_{\rm out}$,
  is the only trained quantity (Sec.~\ref{sec:method-qrc} and Fig.~\ref{fig:qrc-loop}). The quantum circuit therefore
  encodes the latent state, which has few components, instead of the physical state.}
  \label{fig:pipeline}
\end{figure*}

In a chaotic dissipative system, the solution converges to an attractor, whose dimension is typically much smaller than
$N$~\cite{ozalp2025stability}. This suggests that the dynamics can be described with far fewer variables than grid
points. We exploit this property with three steps (Fig.~\ref{fig:pipeline}a). First, we compress the state
onto a low-dimensional latent space with a convolutional autoencoder (Fig.~\ref{fig:pipeline}b). Second, we propagate
the latent state in time with an RF-QRC (Fig.~\ref{fig:pipeline}c). Third, we decode the forecast to obtain the
physical state. The quantum circuit therefore encodes the latent state, which has few components, instead of the
physical state. We define the CAE-RFQRC as the complete architecture comprising the convolutional encoder, the RF-QRC
and the decoder.

The autoencoder and the RF-QRC are trained separately. We train the autoencoder first (Sec.~\ref{sec:details-cae}), and
we keep it fixed when we train the readout of the RF-QRC (Sec.~\ref{sec:details-protocol}). The error of the forecast
of the physical state therefore has two sources, which are the reconstruction and the propagation. For this reason, we
assess the autoencoder on its own in Sec.~\ref{sec:dec-latent}, before any forecast. When the autoencoder is the
identity, the strategy reduces to forecasting the physical state directly with an
RF-QRC~\cite{ahmed2024prediction}.

\subsection{Compression with a convolutional autoencoder}
\label{sec:method-compress}

The goal of the compression is to describe the state with as few variables as possible, from which the state can be
reconstructed. We achieve this with an autoencoder, which consists of two networks, an encoder and a decoder, trained
to reproduce their input~\cite{ozalp2025stability,ozalp2026realtime} (Fig.~\ref{fig:pipeline}b). The encoder,
$\mathcal{E}$, maps the state, $\mathbf{u}\in\mathbb{R}^{N}$, to the latent state,
$\mathbf{y}\in\mathbb{R}^{N_{\rm lat}}$, with $N_{\rm lat}\ll N$. The decoder, $\mathcal{D}$, maps the latent state
back to the physical space, so that
\begin{equation}
  \mathbf{y}=\mathcal{E}(\mathbf{u}), \qquad \mathcal{D}\big(\mathcal{E}(\mathbf{u})\big)\approx\mathbf{u},
  \label{eq:autoencoder}
\end{equation}
where $\mathcal{D}(\mathcal{E}(\mathbf{u}))$ is the reconstructed state.

The encoder and the decoder are convolutional neural networks, which account for the spatial structure of the
field~\cite{ozalp2025stability}. Mo \textit{et al.}~\cite{mo2024decoder} discussed the relation between principal
component analysis and bias-free linear autoencoders trained with a squared loss and $L_2$ regularization. Here, the
convolutions constrain the weights, and the networks have biases and nonlinear activation functions, which make the
compression nonlinear (Table~\ref{tab:cae}). The encoder normalizes $\mathbf{u}$ and scales
each latent component to $[0,1]$ on the training data, and the decoder applies the inverse operations
(Sec.~\ref{sec:details-cae}). This fixes the range of the rotation angles of the quantum circuit
(Sec.~\ref{sec:details-circuits}).

The latent dimension, $N_{\rm lat}$, sets how much the state is compressed. As a rule of thumb, we choose a latent
dimension larger than the estimated dimension of the attractor~\cite{magri2024prediction,ozalp2025stability}. We
estimate this dimension by the Kaplan--Yorke dimension [Eq.~\eqref{eq:dky}]. For example, the Kaplan--Yorke dimension of the test case
of this paper is approximately 4.25 (Sec.~\ref{sec:dec-latent}). This choice does not guarantee an accurate
reconstruction, because the autoencoder introduces approximation errors~\cite{ozalp2025stability}.

\subsection{Time propagation with a recurrence-free quantum reservoir computer}
\label{sec:method-qrc}

The goal of the propagation is to forecast the latent state. The RF-QRC combines the latent state at the current time
step with a stored reservoir state, which carries the memory of the past inputs, to predict the latent state at the
next time step (Fig.~\ref{fig:pipeline}c).

In reservoir computing, the input drives a fixed dynamical system, the reservoir, and only a linear readout of the
reservoir is trained~\cite{ahmed2024prediction}. In a quantum reservoir computer, the reservoir is a quantum
circuit~\cite{ahmed2024prediction}. The state of $n$ qubits is a unit vector, $|\psi\rangle$, in a complex vector space
of dimension $2^n$, which is transformed by unitary operators, the quantum gates~\cite{nielsen2010quantum}. A
measurement of the qubits returns the basis state $|k\rangle$, $k=0,\dots,2^n-1$, with probability
$|\langle k|\psi\rangle|^2$~\cite{nielsen2010quantum}. The readout acts on a time average of these $2^n$ probabilities,
so a few qubits provide a large reservoir. For example, 13 qubits provide $2^{13}=8192$ probabilities.

A reservoir needs a memory of the past inputs. In the traditional, i.e., recurrent, quantum reservoir
computer~\cite{pfeffer2022hybrid,ahmed2024prediction}, the previous reservoir state, which has $2^n$ components, is encoded back in the
circuit at every time step. The depth of the circuit therefore grows exponentially with $n$, which is a
bottleneck~\cite{ahmed2024prediction}. Other
recurrent designs load one probability per qubit back on the circuit~\cite{pfeffer2023reduced}. The
recurrence-free architecture of Ahmed \textit{et al.}~\cite{ahmed2024prediction}, which we employ, avoids this
bottleneck: the circuit encodes the current input only,
and the memory is a classical post-processing step~\cite{ahmed2025optimal}. The reservoir state is never loaded back
on the quantum computer. The depth of the circuit therefore does not grow exponentially with the number of qubits, and
the circuits of the training phase can be executed in parallel~\cite{ahmed2024prediction,ahmed2025optimal}.

\medskip
Let $t_i=i\,\Delta t$ be the $i$th time step, where $\Delta t$ is the sampling interval of the data (Sec.~\ref{sec:ks}).
At each time step, the latent state, $\mathbf{y}(t_i)$, is encoded in a circuit of $n$ qubits as
\begin{equation}
  |\psi(t_{i+1})\rangle = V(\boldsymbol{\alpha})\,U\big(\mathbf{y}(t_i)\big)\,|0\rangle^{\otimes n},
  \label{eq:circuit}
\end{equation}
where $|0\rangle^{\otimes n}$ is the state in which each of the $n$ qubits is in its basis state
$|0\rangle$~\cite{nielsen2010quantum}, from which the circuit starts at every time step. The quantum encoding, $U(\mathbf{y})$,
writes the latent state into the angles of rotations of the qubits. The fixed block, $V(\boldsymbol{\alpha})$, is a
circuit with random angles, $\boldsymbol{\alpha}$, which are drawn once and never trained. We describe both in
Sec.~\ref{sec:details-circuits} (Fig.~\ref{fig:circuits}). The reservoir activations are the probabilities of the $2^n$
basis states
\begin{equation}
  \hat{r}_k(t_{i+1}) = \big|\langle k|\psi(t_{i+1})\rangle\big|^2, \qquad k=0,\dots,2^n-1.
  \label{eq:activation}
\end{equation}
Because the circuit starts from $|0\rangle^{\otimes n}$ at every time step, the activations depend only on the current
input. The memory is provided by a classical leaky average, in which the reservoir state,
$\mathbf{r}\in\mathbb{R}^{N_r}$ with $N_r=2^n$, evolves as
\begin{equation}
  \mathbf{r}(t_{i+1}) = (1-\varepsilon)\,\mathbf{r}(t_i) + \varepsilon\,\hat{\mathbf{r}}(t_{i+1}),
  \label{eq:leaky}
\end{equation}
where $\varepsilon\in(0,1]$ is a user-defined leak rate~\cite{ahmed2024prediction,ahmed2025optimal}. The leaky average
of Eq.~\eqref{eq:leaky} is a low-pass filter of the activations~\cite{ahmed2025optimal}. A small leak rate retains
the past inputs for a long time, whereas $\varepsilon=1$ retains none of them, which is the limit of an extreme learning
machine~\cite{ahmed2025robust}. The prediction of the next latent state is a linear readout of the reservoir state
\begin{equation}
  \hat{\mathbf{y}}(t_{i+1}) = \mathbf{W}_{\rm out}^{T}\,\mathbf{r}(t_{i+1}),
  \label{eq:readout}
\end{equation}
where $\mathbf{W}_{\rm out}\in\mathbb{R}^{N_r\times N_{\rm lat}}$ is the output matrix, which is the only trained quantity
of the reservoir computer.

\begin{figure*}[t]
  \centering
  \includegraphics[width=\textwidth]{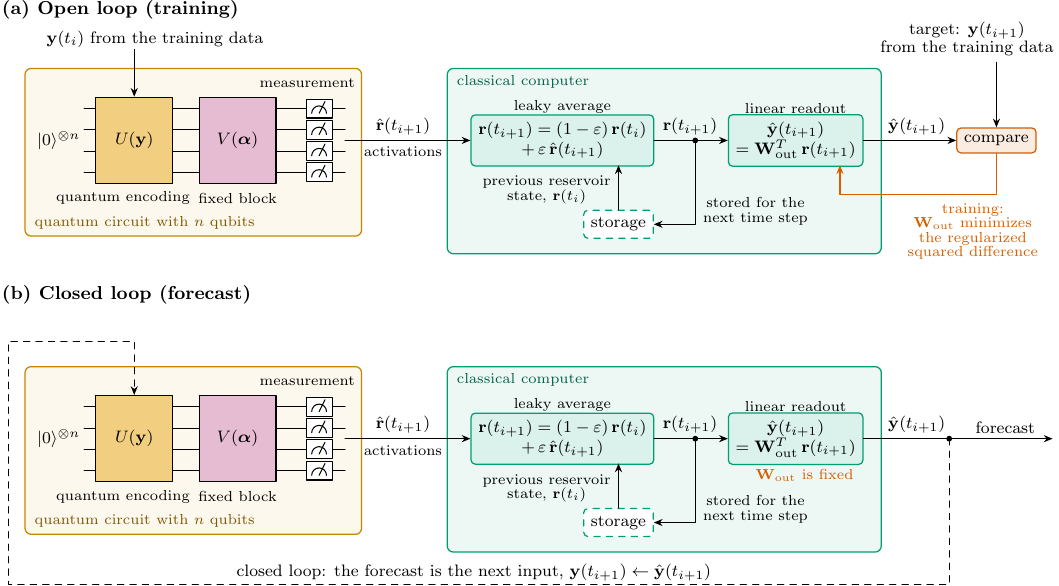}
  \caption{Recurrence-free quantum reservoir computer
  (RF-QRC)~\cite{ahmed2024prediction,ahmed2025robust,ahmed2025optimal}. At every time step, the quantum circuit (orange
  frame) starts from $|0\rangle^{\otimes n}$, encodes the input, applies the fixed block [Eq.~\eqref{eq:circuit}] and
  is measured, which gives the activations [Eq.~\eqref{eq:activation}]. The memory is classical (green frame): the
  previous reservoir state, $\mathbf{r}(t_i)$, is stored on a classical computer and enters the leaky average
  [Eq.~\eqref{eq:leaky}], which is followed by the linear readout [Eq.~\eqref{eq:readout}]. The reservoir state is
  never loaded back on the quantum circuit. (a) Open loop (training): the input and the target are latent states of the
  training data, and $\mathbf{W}_{\rm out}$ minimizes the regularized squared difference [Eq.~\eqref{eq:ridge}].
  (b) After training and validation, the machine is deployed for closed-loop forecasting: the output matrix is fixed,
  and the forecast is the next input (dashed arrow) [Eq.~\eqref{eq:closedloop}].}
  \label{fig:qrc-loop}
\end{figure*}

A reservoir computer must forget the state from which it starts. This is the echo state property, by which the
reservoir state asymptotically becomes independent of its initial condition for a given sequence of
inputs~\cite{ahmed2025robust}. Ahmed \textit{et al.}~\cite{ahmed2025robust} argued that this property is equivalent to
generalized synchronization, in which the state of the reservoir asymptotically becomes a function of the state of the
system that drives it. In the RF-QRC, the difference between two reservoir states that receive the same inputs decays
by a factor $(1-\varepsilon)^k$ after $k$ time steps, as shown by Eq.~\eqref{eq:leaky}. The RF-QRC therefore has the
echo state property by design when it is driven by the data, i.e., in open loop~\cite{ahmed2025robust}. In closed loop,
the input also depends on the reservoir state (Fig.~\ref{fig:qrc-loop}b), so we assess the stability of the forecast
numerically (Sec.~\ref{sec:details-longterm}).

\subsubsection{Training (open loop)}
In the training phase (Fig.~\ref{fig:qrc-loop}a), the circuit is driven by the latent
states of the training data. The reservoir state starts from $\mathbf{r}=\mathbf{0}$ and is first driven by $N_w$ steps
of data, which is the washout. We discard the washout so that the reservoir state is practically independent of its
initial value~\cite{ahmed2024prediction}.
The reservoir states of the remaining $N_{\rm tr}$ steps are the columns of
$\mathbf{R}\in\mathbb{R}^{N_r\times N_{\rm tr}}$, and the targets, $\mathbf{y}(t_{i+1})$, are the columns of
$\mathbf{Y}_{\rm d}\in\mathbb{R}^{N_{\rm lat}\times N_{\rm tr}}$. The output matrix minimizes the squared error of the
readout with Tikhonov regularization~\cite{ahmed2024prediction}, which gives the linear system
\begin{equation}
  \big(\mathbf{R}\mathbf{R}^{T} + \beta\,\mathbf{I}\big)\,\mathbf{W}_{\rm out} = \mathbf{R}\,\mathbf{Y}_{\rm d}^{T},
  \label{eq:ridge}
\end{equation}
where $\mathbf{I}$ is the identity matrix, and $\beta$ is the user-defined Tikhonov parameter, which is non-negative.
The training therefore amounts to the solution of one linear system.

\subsubsection{Forecast (closed loop)}
After training and validation (Sec.~\ref{sec:details-protocol}), the RF-QRC is deployed
for forecasting (Fig.~\ref{fig:qrc-loop}b). After a washout, the prediction is fed back as the next input,
$\mathbf{y}(t_{i+1})\leftarrow\hat{\mathbf{y}}(t_{i+1})$, so that the reservoir evolves autonomously as
\begin{equation}
  \mathbf{r}(t_{i+1}) = (1-\varepsilon)\,\mathbf{r}(t_i)
  + \varepsilon\,\hat{\mathbf{r}}\big(\mathbf{W}_{\rm out}^{T}\mathbf{r}(t_i)\big),
  \label{eq:closedloop}
\end{equation}
where $\hat{\mathbf{r}}(\cdot)$ are the activations of Eq.~\eqref{eq:activation} for a given input.

\subsection{Decoding}
\label{sec:method-decode}

The forecast of the physical state, which is what we wish to know, is the decoded forecast of the latent state,
$\hat{\mathbf{u}}(t_i)=\mathcal{D}\big(\hat{\mathbf{y}}(t_i)\big)$. When the equations conserve a quantity that is linear in the state, we can
impose it on the decoded field. We consider the spatial mean, $\langle u\rangle_x$, where $\langle\cdot\rangle_x$
denotes the spatial average. The spatial mean is conserved by equations in conservation form with periodic boundary
conditions, and its value is set by the initial condition. We impose it as
\begin{equation}
  \hat{\mathbf{u}}(t_i) = \mathcal{D}\big(\hat{\mathbf{y}}(t_i)\big)
  - \big\langle\mathcal{D}\big(\hat{\mathbf{y}}(t_i)\big)\big\rangle_x + \langle u\rangle_x.
  \label{eq:meanfix}
\end{equation}
This correction requires no training, and it removes the error of the decoder in the spatial mean, which the
Kuramoto--Sivashinsky equation conserves (Sec.~\ref{sec:ks}).

We apply Eq.~\eqref{eq:meanfix} to the decoded fields of the long-term statistics (Sec.~\ref{sec:details-longterm}) and
of Fig.~\ref{fig:dec-best}. Unless specified otherwise, we measure the valid prediction time in the latent space, in
which the correction plays no role.

\subsection{Performance metrics}
\label{sec:method-metrics}

We assess a forecast in three ways, which are the time-accurate forecast, the long-term statistics, and the invariant
properties of the attractor. Because one of the characteristic time scales of chaos is the Lyapunov time, which is
defined as the inverse of the leading Lyapunov exponent, $\lambda_1$, we measure time in Lyapunov times (LT). The
leading Lyapunov exponent is the average exponential rate at which two nearby trajectories diverge.

\subsubsection{Time-accurate forecast}
We measure the error of a forecast by the normalized root-mean-square error
\begin{equation}
  \mathrm{NRMSE}(t_i) = \frac{1}{\sigma_y}\sqrt{\frac{1}{N_{\rm lat}}\sum_{j=1}^{N_{\rm lat}}\big(y_j(t_i)-\hat{y}_j(t_i)\big)^2},
  \label{eq:nrmse}
\end{equation}
where $y_j$ and $\hat{y}_j$ are the $j$th components of the true and the predicted latent states, respectively, and
$\sigma_y^2$ is the variance of the latent training data, averaged over the components. The valid prediction time (VPT)
is the time, in Lyapunov times, that a forecast takes to exceed an NRMSE of 0.5, as in Refs.~\cite{vlachas2020backpropagation,tran2020higher,ahmed2024prediction}. For the
physical field, we replace the latent components in Eq.~\eqref{eq:nrmse} by the $N$ values of the field, and $\sigma_y$
by the root-mean-square of $u$ over the training data, $\sigma_u$ (Sec.~\ref{sec:ks}).

\subsubsection{Long-term statistics and invariant properties}
Although the time-accurate prediction of a chaotic system is
hindered by the exponential instability, the long-term statistics and the other ergodic properties of the solution are
less sensitive to the initial condition. This is why we employ them to characterize the forecasts beyond the valid
prediction time. First, we compute the long-term statistics of long closed-loop forecasts, i.e., the probability
density functions (PDFs) and the energy spectrum (Sec.~\ref{sec:details-longterm}). Second, we compute the Lyapunov
spectrum, $\lambda_1\ge\lambda_2\ge\dots$, of the closed-loop system of
Eq.~\eqref{eq:closedloop}~\cite{margazoglou2023stability,ozalp2025stability}. Third, we compute the Kaplan--Yorke
dimension
\begin{equation}
  D_{\rm KY} = m + \frac{\sum_{i=1}^{m}\lambda_i}{|\lambda_{m+1}|},
  \label{eq:dky}
\end{equation}
where $m$ is the largest index for which $\sum_{i=1}^{m}\lambda_i\ge0$. We compare these quantities with those of the
reference solution through three criteria, which we define in Sec.~\ref{sec:details-longterm}.

\section{Implementation}
\label{sec:method-details}

\subsection{Autoencoder}
\label{sec:details-cae}

The encoder, $\mathcal{E}(\cdot)$ in Eq.~\eqref{eq:autoencoder}, consists of six convolutional layers, which
progressively reduce the number of spatial degrees of freedom and increase the
number of channels, and a linear layer, which returns the latent state (Fig.~\ref{fig:pipeline}b and
Table~\ref{tab:cae}). The decoder structurally mirrors the encoder with a linear layer and five pairs of transposed convolutions. The nonlinear activation
functions are hyperbolic tangents, except at the output of the encoder, at which a sigmoid maps each latent component
into $(0,1)$. We select the architecture following
Ref.~\cite{ozalp2025stability}: the numbers of channels and the kernel sizes of the encoder coincide with those of
its autoencoder for the same number of grid points. We consider $N_{\rm lat}\in\{6,8,10,12,20\}$, which are larger than the Kaplan--Yorke dimension
(Sec.~\ref{sec:method-compress}). We choose 8 and 10, at and just above the dimension of the inertial
manifold, 8~\cite{ding2016estimating}, and 6, 12 and 20 to test stronger and weaker compression.

The input of the encoder is divided by $u_{\max}$, which is the maximum of $|u|$ over the 16 training trajectories of
Sec.~\ref{sec:ks}, with their washouts, and the output of the decoder is multiplied by $u_{\max}$. Each latent
component is then scaled to $[0,1]$ with its minimum and its maximum over the same data. Validation and test data may
therefore leave this range slightly. The autoencoders are implemented in PyTorch. Each autoencoder is trained once (mean squared error, Adam optimizer,
200 epochs, weights of the last epoch).

\begin{table}[t]
  \caption{Layers of the convolutional autoencoder. Conv: one-dimensional convolution; TConv: transposed convolution;
  Pad.: padding; --: no activation. The length is the number of spatial degrees of freedom at the output of the layer. The output of the
  decoder's linear layer is reshaped into 64 channels of length 2. Every layer has biases. The convolutions of the encoder have no padding, so the encoder does not employ the
  last 34 grid points, whereas the decoder reconstructs all of them. The autoencoders have from 24\,229
  ($N_{\rm lat}=6$) to 27\,827 ($N_{\rm lat}=20$) parameters.}
  \label{tab:cae}
  \begin{ruledtabular}
  \begin{tabular}{lccccl}
    Layer & Channels & Kernel, stride & Pad. & Length & Activation \\
    \hline
    \multicolumn{6}{l}{Encoder} \\
    Conv   & $1\to2$            & 8, 2 & 0 & 253 & $\tanh$ \\
    Conv   & $2\to4$            & 8, 2 & 0 & 123 & $\tanh$ \\
    Conv   & $4\to8$            & 5, 2 & 0 & 60  & $\tanh$ \\
    Conv   & $8\to16$           & 5, 3 & 0 & 19  & $\tanh$ \\
    Conv   & $16\to32$          & 3, 3 & 0 & 6   & $\tanh$ \\
    Conv   & $32\to64$          & 3, 3 & 0 & 2   & $\tanh$ \\
    Linear & $128\to N_{\rm lat}$ &    &   &     & sigmoid \\
    \hline
    \multicolumn{6}{l}{Decoder} \\
    Linear & $N_{\rm lat}\to128$ &     &   & 2   & $\tanh$ \\
    TConv  & $64\to32$          & 3, 3 & 0 & 6   & -- \\
    TConv  & $32\to32$          & 3, 1 & 0 & 8   & $\tanh$ \\
    TConv  & $32\to16$          & 5, 3 & 0 & 26  & -- \\
    TConv  & $16\to16$          & 3, 1 & 1 & 26  & $\tanh$ \\
    TConv  & $16\to8$           & 5, 3 & 0 & 80  & -- \\
    TConv  & $8\to8$            & 3, 1 & 0 & 82  & $\tanh$ \\
    TConv  & $8\to4$            & 8, 3 & 0 & 251 & -- \\
    TConv  & $4\to4$            & 3, 1 & 0 & 253 & $\tanh$ \\
    TConv  & $4\to2$            & 8, 2 & 0 & 512 & -- \\
    TConv  & $2\to1$            & 3, 1 & 1 & 512 & $\tanh$ \\
  \end{tabular}
  \end{ruledtabular}
\end{table}

\subsection{Quantum circuits}
\label{sec:details-circuits}

\begin{figure*}[tp]
  \centering
  \includegraphics[width=\textwidth]{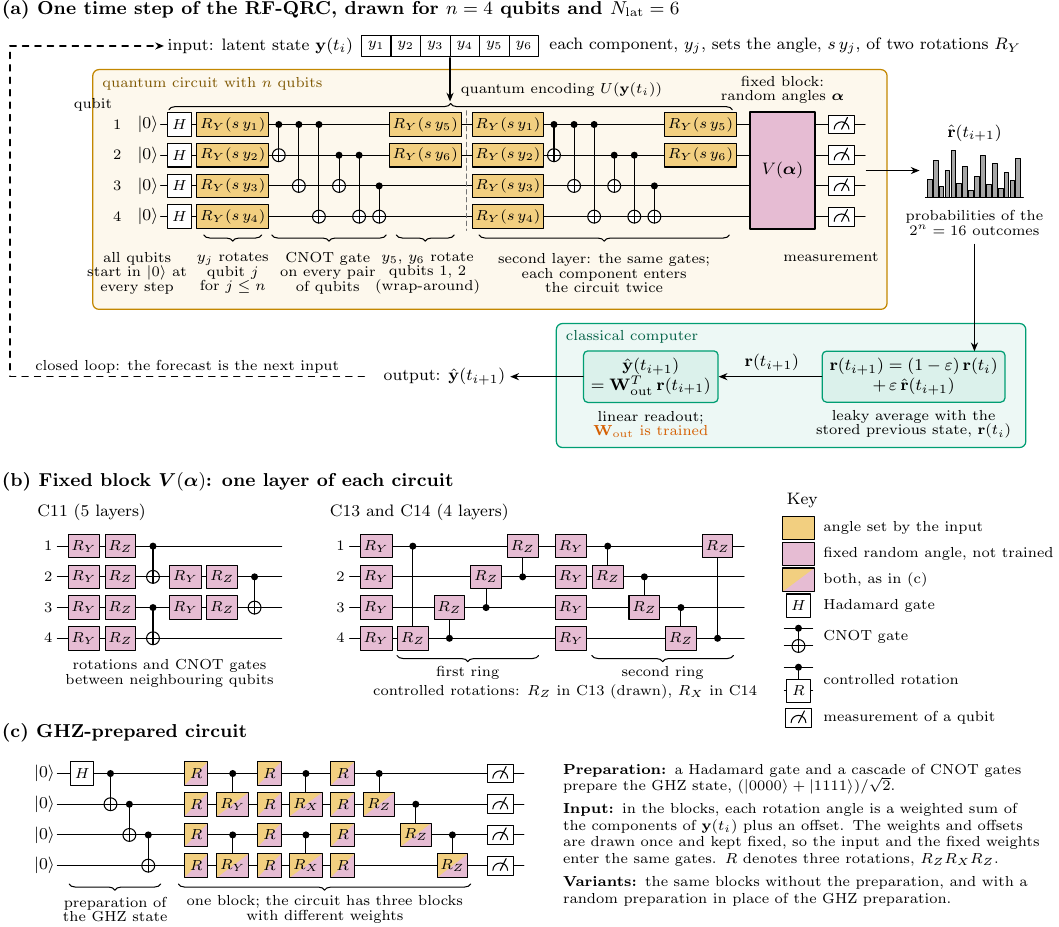}
  \caption{Quantum circuits of the RF-QRC, drawn for $n=4$ qubits (the numerical tests employ 6 to 13 qubits).
  Orange gates have an angle that is set by the input, purple gates have a fixed random angle, which is not trained,
  and white gates have no angle. (a) One time step for $N_{\rm lat}=6>n$
  [Eqs.~\eqref{eq:circuit}--\eqref{eq:readout}]; $s$ is the input scaling. In each of the two identical layers of the quantum encoding,
  $U(\mathbf{y})$, the component $y_j$ rotates qubit $j$ for $j\le n$, a CNOT gate acts on every pair of qubits, and
  the remaining components, $y_5$ and $y_6$, rotate qubits 1 and 2 again. Each latent component therefore enters the
  circuit twice. (b) One layer of the fixed block, $V(\boldsymbol{\alpha})$, of C11 (five layers) and of C13 and C14
  (four layers). In C13 and C14 with four qubits, qubit $k$ controls a rotation of qubit $k-1$ in the first ring and of
  qubit $k-3$ in the second ring, modulo $n$; when $n$ is a multiple of three, the second ring has only $n/3$ controlled
  rotations (Table~\smref{tab:circuits} of the Supplemental Material). (c) GHZ-prepared circuit, of which one of the three blocks is drawn
  (Sec.~\ref{sec:details-circuits}, and Sec.~\smref{app:circuits} of the Supplemental Material).}
  \label{fig:circuits}
\end{figure*}

The circuit of Eq.~\eqref{eq:circuit} has four steps (Fig.~\ref{fig:circuits}a): the $n$ qubits are initialized in
$|0\rangle$, the quantum encoding, $U(\mathbf{y})$, loads the latent state, the fixed block, $V(\boldsymbol{\alpha})$,
randomizes the encoded state, and the measured probabilities are the activations of Eq.~\eqref{eq:activation}.

\subsubsection{Quantum encoding}
The goal of the quantum encoding is to load the classical latent state on the qubits. The input is the latent
state, $\mathbf{y}$, which consists of $N_{\rm lat}$ real numbers. The output is the quantum state
$U(\mathbf{y})|0\rangle^{\otimes n}$, which depends on $\mathbf{y}$ through trigonometric functions of its
components~\cite{schuld2021effect}. We employ an angle encoding, in which each latent component is the angle of a
rotation of one qubit (Fig.~\ref{fig:circuits}a).

In detail, $U(\mathbf{y})$ applies a Hadamard gate to each of the first $\min(N_{\rm lat},n)$ qubits, followed by two
identical layers. Each layer follows the fully entangling layer of Ref.~\cite{ahmed2024prediction} and has three parts.
First, the rotation $R_Y(s\,y_j)$ acts on qubit $j$ for $j\le\min(N_{\rm lat},n)$, where $s$ is the input scaling.
Second, a CNOT gate acts on every pair of qubits, which can entangle them. Third, when $N_{\rm lat}>n$, the remaining
rotations, $R_Y(s\,y_j)$ with $j>n$, act on qubit $1+\mathrm{mod}(j-1,n)$, with the qubits numbered $1,\dots,n$. Each latent component therefore enters the circuit twice, once in each layer (Fig.~\ref{fig:circuits}a). When
$N_{\rm lat}<n$, the last $n-N_{\rm lat}$ qubits are acted on by the CNOT gates only. In these operations, the Hadamard
gate places a qubit that starts in $|0\rangle$ in an equal superposition of $|0\rangle$ and $|1\rangle$; $R_Y(\theta)$
rotates the state of a qubit by the angle $\theta$ about the $y$ axis; and the CNOT gate flips one qubit when another
qubit is in $|1\rangle$~\cite{nielsen2010quantum}.

The input scaling, $s$, sets the range of the angles. Because each $y_j$ lies in $[0,1]$ on the training data
(Sec.~\ref{sec:method-compress}), the angles span $[0,s]$. The scaling matters because the activations
are trigonometric polynomials of the angles~\cite{schuld2021effect}, with period $2\pi$ in each angle. The scaling
therefore sets the fraction of a period that the training data span. In the codes of
Ref.~\cite{ahmed2025robust}, the data are scaled to $[0,1]$ and enter the rotations directly, i.e., $s=1$. We also
employ $s=1$, i.e., approximately one sixth of a period, which gave bounded forecasts in preliminary tests, and we
treat $s$ as a hyperparameter in numerical test S (Sec.~\ref{sec:dec-bandwidth}).

The quantum encoding explains why we compress the state before the propagation (Sec.~\ref{sec:method-idea}). Because each
component of the input enters two rotations, encoding the discretized state directly would require $2N$ rotations,
i.e., 1024 rotations for the 512 grid points of Sec.~\ref{sec:ks}. With $n\ll N$ qubits, many of the
rotations with $j>n$ act in succession on the same qubit. Successive rotations about the same axis on the same qubit
add, so the circuit depends only on the sum of their angles, and different inputs can give the same encoded state. This already occurs for
$N_{\rm lat}=20$ with $n=6$ and $n=8$, for which some components enter the circuit only through their sum (e.g.,
$y_9+y_{17}$ for $n=8$). In the quantum encoding of
Ref.~\cite{ahmed2024prediction}, when the number of components exceeds the number of qubits, the encoding layer is repeated,
and the circuit becomes deeper. In both cases, encoding the discretized state directly is not computationally ideal,
which is why we encode the latent state.

\subsubsection{Fixed block}
The fixed block, $V(\boldsymbol{\alpha})$, provides the randomization of the
reservoir~\cite{ahmed2024prediction}. Its input is the encoded state, and its output is the state that is measured. The
fixed block sets how the trigonometric functions of the input are combined in each activation. The fixed block differs from that
of Ref.~\cite{ahmed2024prediction}. We take $V(\boldsymbol{\alpha})$ from circuits 11, 13 and 14 of Sim \textit{et
al.}~\cite{sim2019expressibility}, which we call C11, C13 and C14 (Fig.~\ref{fig:circuits}b). We choose them for their expressibility and entangling
capability~\cite{sim2019expressibility}.
The three circuits differ in the gates that connect the qubits. Circuit C11 has five layers, each of which applies
$R_Y$ and $R_Z$ rotations and CNOT gates between neighbouring qubits. Circuits C13 and C14 have four layers, each of
which applies $R_Y$ rotations and two rings of controlled rotations, between qubits at distance one and three. The
controlled rotations are controlled-$R_Z$ gates in C13 and controlled-$R_X$ gates in C14.

As in Ref.~\cite{ahmed2024prediction}, the angles, $\boldsymbol{\alpha}$, are drawn from the uniform distribution
$\mathcal{U}(0,4\pi)$, once for each circuit, number of qubits and seed of the random number generator. We retain the same angles for every latent
dimension, leak rate and Tikhonov parameter. Comparisons across these parameters are therefore made with the same
fixed block. The depth of the fixed block is
constant for C11 and varies with $n$ for C13 and C14, as listed in Table~\smref{tab:circuits} of the SM.

\subsubsection{GHZ-prepared circuit}
In the circuits above, the qubits start from $|0\rangle^{\otimes n}$, in which they are
not entangled. We also test a design in which the qubits are entangled before the input is encoded, to assess whether
this state preparation improves the forecast. The input and the output are the same as before, i.e., the latent state
and the $2^n$ probabilities.

The circuit has two parts (Fig.~\ref{fig:circuits}c). First, a Hadamard gate on the first qubit and a cascade of CNOT
gates prepare the Greenberger--Horne--Zeilinger (GHZ) state, in which all the qubits are entangled. Second, three
blocks of rotations and controlled rotations act on this state. In contrast to the circuits above, each rotation angle
in these blocks is a weighted sum of the latent components plus an offset. The weights and offsets are drawn once and
kept fixed. The input and the random weights therefore enter the same gates, and $U$ and $V$ of Eq.~\eqref{eq:circuit} are not separate.

Connerty \textit{et al.}~\cite{connerty2026leveraging} applied a GHZ unitary to a recurrent quantum register. We adapt
their design to the RF-QRC, i.e., we initialize all the qubits in $|0\rangle$ at each time step, and we read out all
the $2^n$ probabilities. To isolate the effect of the GHZ state, we test the
same circuit without state preparation, and with a random preparation of low depth in place of the GHZ state. For each seed, the three circuits share the weights of the blocks, so they differ only in the
preparation. Section~\smref{app:circuits} of the SM gives the gates and the distributions of the weights.

\subsubsection{Diagnostics of the activations}
In numerical test C, we examine the activations themselves, without a
closed-loop forecast. We measure how many directions contribute to the variance of a vector by the participation ratio,
$\mathrm{PR}=(\sum_i\mu_i)^2/\sum_i\mu_i^2$, where $\mu_i$ are the eigenvalues of the covariance matrix of the vector.
The participation ratio is one when the variance is along one direction, and it is equal to the number of components
when the variance is the same in all directions. We distinguish the instantaneous activations, $\hat{\mathbf r}$, from
the reservoir states, $\mathbf r$, which also depend on the leak rate.

\subsubsection{Simulation}
We simulate the circuits on a classical computer. The reported results come from circuits defined in
PennyLane~\cite{bergholm2018pennylane}. The released code defines equivalent circuits in
Qiskit~\cite{javadiabhari2024qiskit}. Both implementations propagate the state vector in double precision with
JAX~\cite{bradbury2018jax}. In all the numerical tests, we compute the probabilities of Eq.~\eqref{eq:activation}
exactly from the state vector, and we neglect hardware noise. On a quantum computer, the probabilities are estimated
from a finite number of measurements. We test this effect separately by sampling the probabilities during the forecast
(Sec.~\ref{sec:dec-best}).

\subsection{Training, selection and test}
\label{sec:details-protocol}

We train each readout, select its hyperparameters and measure its performance on independent training, validation
and test trajectories (Sec.~\ref{sec:ks}, and Fig.~\ref{fig:protocol} in Appendix~\ref{app:tests}). In every phase, the washout lasts 10~LT. This
procedure applies to the closed-loop forecasts of numerical tests A (hyperparameter study), S (input scaling), B
(training length) and D (state preparation). Test C examines the activations without a closed-loop forecast
(Table~\ref{tab:experiments} in Appendix~\ref{app:tests}).

\subsubsection{Training}
Each training trajectory has its own washout. The matrices $\mathbf{R}\mathbf{R}^{T}$ and
$\mathbf{R}\mathbf{Y}_{\rm d}^{T}$ of Eq.~\eqref{eq:ridge} are summed over the training trajectories. We scale the
Tikhonov parameter by the mean eigenvalue of the matrix $\mathbf{R}\mathbf{R}^{T}$ of Eq.~\eqref{eq:ridge}, i.e., $\beta=\beta_0\,\mathrm{tr}(\mathbf{R}\mathbf{R}^{T})/N_r$, so that the values of $\beta_0$
are comparable across numbers of qubits, leak rates and training lengths. We solve Eq.~\eqref{eq:ridge} for every
combination of $\beta_0$, $\varepsilon$ and training length (Appendix~\ref{app:tests}). Tests A, S and D fit the
readout on the first eight training trajectories, and test B on the first 1 to 16, whereas the scaling of the latent
components (Sec.~\ref{sec:details-cae}) and the normalization of Eq.~\eqref{eq:nrmse} are fixed with all 16 training
trajectories. The inputs that train the readout therefore need not span the whole interval $[0,1]$.

\subsubsection{Selection}
We select the hyperparameters with the time-accurate forecast on the validation data, so the test
data are not employed to select $\beta_0$ or $\varepsilon$. We forecast in closed loop with each trained readout on the
validation windows (Fig.~\ref{fig:protocol}), and we compute the mean VPT. For each leak rate and training length, we
rank the values of $\beta_0$ by mean validation VPT, favouring the stronger regularization in a tie. Tests A, B and D
take the highest-ranked value. Test S takes the first of the top three that passes a stability check on validation
data (Appendix~\ref{app:tests}). If none passes, we keep the highest-ranked value. In tests A and S, we then select the
leak rate with the largest mean validation VPT for each latent dimension, circuit, number of qubits and seed. Test B
keeps the combinations of circuit, number of qubits and leak rate prescribed by test A. Test D retains every leak rate, to
compare each readout with the GHZ-prepared circuit of test A at the same leak rate. We also report the one-step validation error, which is the NRMSE of the open-loop prediction, averaged over the
last Lyapunov time of the washout of each validation window. This error is not employed in the selection.

\subsubsection{Test}
For every leak rate and training length, we forecast in closed loop with the selected readout on the test windows
(Fig.~\ref{fig:protocol}), counting the time from the first predicted state. The test VPT is the mean of the VPT over
the test windows. If the NRMSE does not exceed 0.5 within a window, the VPT is the length of the window. Where stated,
we cap each VPT before averaging at the numerical horizon, beyond which the reference solution itself depends on the
time step (Appendix~\ref{app:tests}).

\subsection{Long-term statistics, Lyapunov exponents and criteria}
\label{sec:details-longterm}

Beyond the VPT, we assess the long-term statistics and the invariant properties of every tested readout
(Sec.~\ref{sec:method-metrics}), and we summarize the outcome with three criteria.

\subsubsection{Long-term forecasts}
For each tested readout, we compute four closed-loop forecasts of 120~LT, the long-term forecasts,
from four test trajectories after a washout (Fig.~\ref{fig:protocol}). We discard the first 10~LT of each forecast as a
transient, and we treat the remaining $4\times110$~LT as one sample.

\subsubsection{Statistics}
We compare five statistics with those of the 24 test trajectories, which we call the reference.
These are (i) the PDFs of the latent components; (ii) the PDF of $u$; (iii) the PDF of the energy,
$\langle u^2\rangle_x$; (iv) the time-averaged energy spectrum; and (v) the joint PDF of the spatial derivatives,
$(u_x,u_{xx})$. The first three describe the values that the solution takes, the fourth describes how the energy is
distributed among the spatial scales, and the fifth describes the spatial gradients. The distances are the Wasserstein-1
distance for the one-dimensional PDFs, the root-mean-square logarithmic ratio of the spectra, and the Hellinger
distance for the joint PDF, which are zero when the two statistics coincide (Sec.~\smref{app:statistics} of the SM).

\subsubsection{Reference values of the distances}
A distance can be interpreted only relative to a reference value, because
the distance between two finite samples of the true solution is not zero. First, the finite-time error estimates the
distance that is due to the finite duration of the long-term forecasts. For each of the five distances, it is the largest
distance between the reference and the first 110~LT of four test trajectories, over the six disjoint groups of four.
Each group is part of the reference, and, for the physical field, the groups are sampled every second time step and the
reference every fourth (Sec.~\smref{app:statistics} of the SM). Second, the autoencoder error is the distance between the
reference and the decoded test data, both sampled every fourth time step. It measures the effect of the autoencoder on
the four distances of the physical field. Both values are empirical, so a forecast can have a smaller distance than the
autoencoder error.

\subsubsection{Lyapunov exponents}
We compute the eight leading Lyapunov exponents of the closed-loop system of
Eq.~\eqref{eq:closedloop} with the QR method of Benettin \textit{et
al.}~\cite{benettin1980lyapunov,benettin1980lyapunov2}. The Jacobian of Eq.~\eqref{eq:closedloop} is computed by
automatic differentiation, and the tangent vectors are re-orthonormalized at every time step. The calculation starts
after a washout on a fifth test trajectory. We discard the first 400 steps and retain the following 6000 steps, i.e.,
1500 time units. Eight exponents are sufficient to evaluate Eq.~\eqref{eq:dky} when their sum is negative, as it is for
the reference. When the sum of the eight exponents is non-negative, the Kaplan--Yorke dimension is at least eight. We
then record $D_{\rm KY}=8$, and the readout does not satisfy the stability criterion. We set $D_{\rm KY}=0$ when
$\lambda_1<0$. For the reference spectrum of the Kuramoto--Sivashinsky
equation, we subtract the spatial mean of every perturbation, because the data have a fixed spatial mean, and we average
the exponents over $4\times10^4$ time units. The leading exponent is $\lambda_1=0.0486$ per time unit, and the
Kaplan--Yorke dimension is $D_{\rm KY}=4.25$ (Sec.~\smref{app:res-latent} of the SM). The spectrum of the latent dynamics
is described in Sec.~\ref{sec:dec-latent} and Appendix~\ref{app:latent-lyapunov}.

\subsubsection{Three criteria for the long-term behaviour}
We summarize the long-term behaviour of each tested readout with three criteria, each of which
is either satisfied or not. The criteria are evaluated after the selection of Sec.~\ref{sec:details-protocol}, so they
are not employed to select $\beta_0$ or $\varepsilon$. Appendix~\ref{app:thresholds} gives the thresholds.

First, the stability criterion tests whether the closed-loop forecast remains bounded and close to the attractor, i.e.,
whether it does not diverge, collapse or leave the region of the latent space that the dynamics occupy. It has three
conditions: (a) the four long-term forecasts remain finite; (b) in each forecast, the PDFs of the latent components, their
standard deviations and their range remain close to those of the reference; and (c) the leading Lyapunov exponent of
the closed loop is bounded, and its Kaplan--Yorke dimension is smaller than the number of computed exponents.

Second, the statistics criterion tests whether the long-term statistics are as close to the reference as the finite
duration and the autoencoder allow. Each distance is compared with its finite-time error and, for the physical field,
with its autoencoder error.

Third, the dynamics criterion tests whether $\lambda_1$ and $D_{\rm KY}$ of the forecast lie within reference
intervals. Because finite-time exponents vary from one window to another, even for the true system, each interval
extends from the 2.5th to the 97.5th percentile of the values of the Kuramoto--Sivashinsky equation with fixed mean on
26 windows of the same duration as the calculation of the closed loop.

The statistics and the dynamics criteria require the stability criterion.

\section{Results}
\label{sec:dec-results}

We describe the test case and the latent spaces (Secs.~\ref{sec:ks} and \ref{sec:dec-latent}), the hyperparameters
that determine the time-accurate forecast (Secs.~\ref{sec:dec-factorial}--\ref{sec:dec-training}), and the long-term
behaviour and a forecast of the physical field (Secs.~\ref{sec:dec-longterm} and \ref{sec:dec-best}). The details are
in Secs.~\smref{app:res-data}--\smref{app:res-forecast} of the SM.

\subsection{Kuramoto--Sivashinsky equation and data}
\label{sec:ks}

We test the strategy on the Kuramoto--Sivashinsky (KS) equation
\begin{equation}
  u_t + u\,u_x + u_{xx} + u_{xxxx} = 0, \qquad x\in[0,L),
  \label{eq:ks}
\end{equation}
with periodic boundary conditions, which is a model of spatiotemporal
chaos~\cite{cvitanovic2010state,ozalp2025stability}. We set $L=22$, for which the dynamics are
chaotic~\cite{cvitanovic2010state}. We solve the equation on $N=512$ grid points with a Fourier pseudo-spectral method
and a fourth-order exponential time-differencing Runge--Kutta scheme~\cite{kassam2005fourth}, with a time step
$\Delta t=0.25$. Each trajectory starts from a random initial condition, and we discard the first 1000 time
units, which contain the transient.

Each trajectory retains the spatial mean of its initial condition, $c=\langle u\rangle_x$, which can differ between
trajectories. Because the KS equation is invariant under a Galilean transformation, i.e.,
if $u(x,t)$ is a solution, $u(x+at,t)-a$ is also a solution for any constant $a$, we map every
trajectory onto the same mean, $c_{\rm ref}$, as
\begin{equation}
  u_{\rm ref}(x,t) = u\big(x+(c-c_{\rm ref})\,t,\;t\big) - c + c_{\rm ref},
  \label{eq:galilean}
\end{equation}
which removes the relative drift between trajectories with different means (Sec.~\smref{app:res-data} of the SM).

One Lyapunov time (LT) is 82 time steps, which is the integer part of $1/(\lambda_1\Delta t)$ for the leading Lyapunov
exponent of Sec.~\ref{sec:details-longterm}. We generate independent trajectories for training, validation and test
(Fig.~\ref{fig:protocol}), and we normalize the errors of the physical field by the root-mean-square of $u$ over the
training data, $\sigma_u$ (Sec.~\smref{app:res-data} of the SM).

\subsection{Quality of the latent space}
\label{sec:dec-latent}

Because both the reconstruction and the propagation affect the forecast, we first assess the latent spaces on their own
with the reconstruction error and the Lyapunov spectrum of the latent dynamics~\cite{ozalp2025stability}. We find that all the latent spaces
preserve the leading Lyapunov exponent of the KS equation within the uncertainty of the latent estimates, that eight or more latent variables
preserve the Kaplan--Yorke dimension, and that, once the mean is imposed, 10 and 12 latent variables provide the
smallest reconstruction error.

\begin{figure*}[t]
  \centering
  \includegraphics[width=\textwidth]{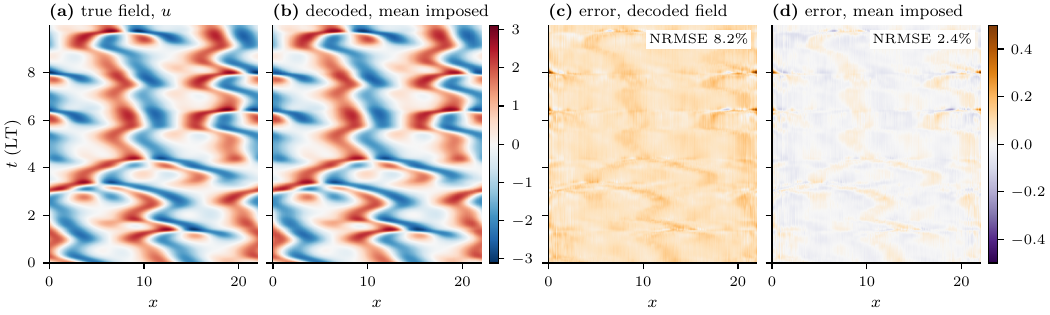}
  \caption{Reconstruction of the Kuramoto--Sivashinsky (KS) field by the autoencoder with latent dimension
  $N_{\rm lat}=10$, over the first 10 Lyapunov times (LT) of the first test forecast. (a) True field, $u(x,t)$.
  (b) Decoded field with the mean imposed, Eq.~\eqref{eq:meanfix}. (c) Error of the decoded field,
  $\mathcal{D}(\mathcal{E}(\mathbf{u}))-\mathbf{u}$ with the notation of Eq.~\eqref{eq:autoencoder}. (d) Error of the
  decoded field with the mean imposed. NRMSE: root-mean-square error, normalized by the root-mean-square of the field,
  $\sigma_u$. The error of the decoded field is an almost uniform offset, which is greatly reduced when the mean is imposed.}
  \label{fig:dec-field}
\end{figure*}

\begin{figure*}[t]
  \centering
  \includegraphics[width=\textwidth]{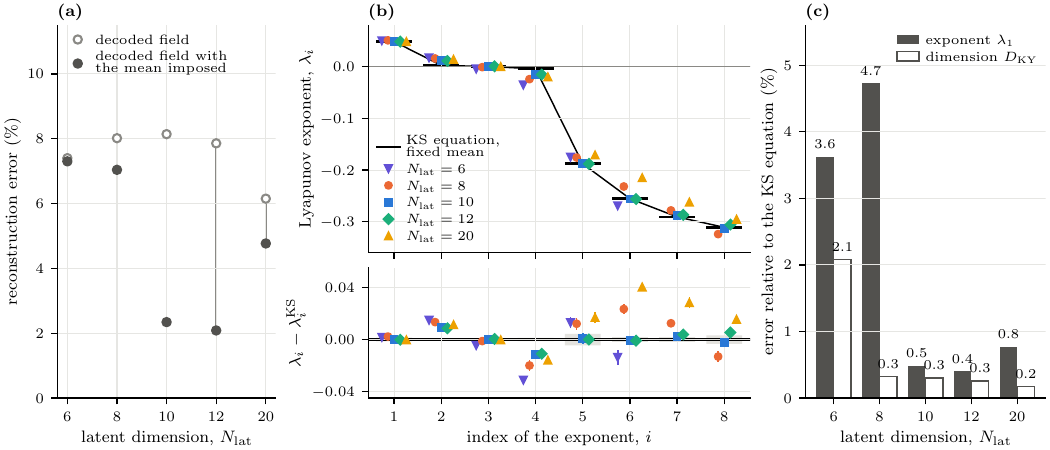}
  \caption{Quality of the latent space for the five latent dimensions, $N_{\rm lat}$. (a) Root-mean-square
  reconstruction error on the test data, normalized by $\sigma_u$. The decoded field (open circles) is
  $\mathcal{D}(\mathcal{E}(\mathbf{u}))$ of Eq.~\eqref{eq:autoencoder}. The decoded field with the mean imposed
  (filled circles) is the same field corrected with Eq.~\eqref{eq:meanfix}. (b) Top: Lyapunov exponents, $\lambda_i$
  (per time unit), of the latent dynamics (markers; bars: 95\% confidence intervals) and of the KS equation with fixed
  mean, $\lambda_i^{\rm KS}$ (black). Bottom: differences, $\lambda_i-\lambda_i^{\rm KS}$; the grey bands are the
  95\% confidence intervals of $\lambda_i^{\rm KS}$. (c) Magnitude of the error of the leading exponent, $\lambda_1$,
  and of the Kaplan--Yorke dimension, $D_{\rm KY}$, relative to the KS equation with fixed mean. The latent
  spaces with $N_{\rm lat}\ge8$ preserve the Kaplan--Yorke dimension, and those with $N_{\rm lat}=10$ and 12 have the
  smallest reconstruction error with the mean imposed, for the autoencoders trained here.}
  \label{fig:dec-latent}
\end{figure*}

\subsubsection{Reconstruction}
The decoder does not enforce the conservation of the mean, so the decoded field is shifted
by an almost uniform offset (Fig.~\ref{fig:dec-field}c), which we remove by imposing the mean with
Eq.~\eqref{eq:meanfix}. For $N_{\rm lat}=10$ and 12, imposing the mean removes more than 90\% of the mean-square error,
whereas most of the error remains for the other latent dimensions (Fig.~\ref{fig:dec-latent}a). Because each
autoencoder is trained once, on different data, these differences also reflect the training.

\subsubsection{Lyapunov spectrum}
The Lyapunov exponents do not change under a smooth and invertible change of
coordinates~\cite{eichhorn2001transformation}, so an autoencoder that were such a change of coordinates would preserve
the spectrum of the KS equation. We compute the spectrum of the latent dynamics by mapping
perturbations of a KS trajectory through the trained encoder and decoder (Appendix~\ref{app:latent-lyapunov}), and we
take its difference from the spectrum of the KS equation as a measure of how much the autoencoder distorts the
dynamics~\cite{ozalp2025stability}. This measure does not separate the effects of the latent dimension, the training
and the decoder. Because
the data have a fixed spatial mean, the reference is the spectrum of the KS equation with fixed mean
(Sec.~\ref{sec:details-longterm}), for which the Kaplan--Yorke dimension is $D_{\rm KY}=4.25$.

Overall, the error is sufficiently small (Fig.~\ref{fig:dec-latent}b,c). The error of the leading exponent is up to approximately
5\%, and the leading exponent of the KS equation lies within the 95\% confidence interval of the leading exponent of
every latent space. The error of the Kaplan--Yorke dimension is smaller. The latent space with $N_{\rm lat}=6$ has the
largest error of the Kaplan--Yorke dimension, although its reconstruction error is similar to that of
$N_{\rm lat}=8$. In conclusion, the reconstruction error alone does not show how well a latent space preserves the
dynamics, so a user should assess a latent space with both the reconstruction error and the Lyapunov spectrum
(details in Sec.~\smref{app:res-latent} of the SM).

\subsection{Hyperparameter study}
\label{sec:dec-factorial}

Which hyperparameters determine how long the forecast is accurate? In numerical test A, we vary the latent dimension,
the fixed circuit (C11, C13 and C14), the number of qubits, the leak rate and the seed in all their combinations
(Appendix~\ref{app:tests}). We find that the valid prediction time (VPT) is mainly determined by
the number of qubits and the latent dimension, whereas it varies little among the three fixed circuits and the seeds. The
leak rate and the Tikhonov parameter govern the stability of the closed loop.

\begin{figure*}[t]
  \centering
  \includegraphics[width=\textwidth]{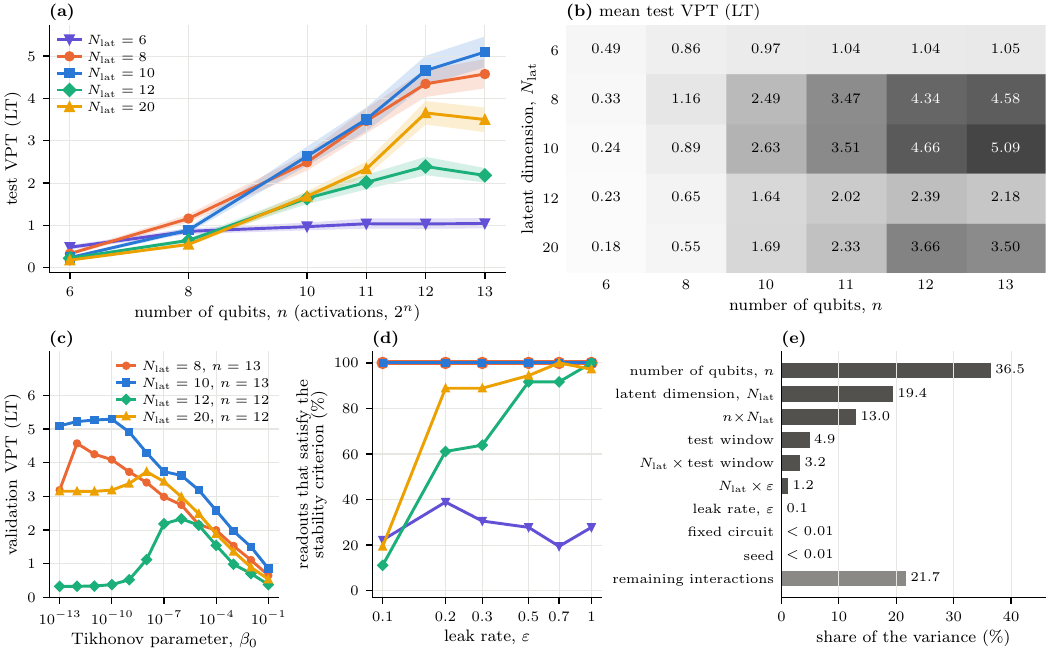}
  \caption{Hyperparameter study (numerical test A) with the fixed circuits C11, C13 and C14. (a) Valid prediction time
  (VPT) on the test data against the number of qubits, $n$, for each latent dimension, $N_{\rm lat}$. Each point is the
  mean over the three circuits, three seeds and 72 test windows for the readouts selected on the validation data; the
  bands are nominal 95\% confidence intervals, obtained by resampling independently the nine combinations of circuit
  and seed and the 72 test windows. (b) The same means for every $N_{\rm lat}$ and $n$. (c) Validation VPT
  against the Tikhonov parameter, $\beta_0$, at the selected leak rate (mean over the circuits and the seeds).
  (d) Percentage of the readouts with $n\ge10$ that satisfy the stability criterion
  (Sec.~\ref{sec:details-longterm}), against the leak rate, $\varepsilon$; colours as in (a); the lines of
  $N_{\rm lat}=8$ and 10 coincide at 100\%. (e) Share of the variance of the test VPT that is explained by each
  hyperparameter, by the test window and by their interactions ($\times$), which are defined in the text. The number
  of qubits and the latent dimension determine the VPT, whereas the separate contributions of the fixed circuit and the
  seed are small.}
  \label{fig:dec-factorial}
\end{figure*}

\subsubsection{Number of qubits and latent dimension}
Each added qubit doubles the number of activations, $2^n$, with
which the readout fits the map from one time step to the next. For $N_{\rm lat}=8$ and 10, the VPT increases with the
number of qubits up to the largest number tested (Fig.~\ref{fig:dec-factorial}a,b), which is consistent with the decrease of the one-step validation error with the number of qubits
(Sec.~\smref{app:res-factorial} of the SM, for $N_{\rm lat}=10$). For $N_{\rm lat}=6$, the VPT saturates, and this latent space has the largest error
of the Kaplan--Yorke dimension (Sec.~\ref{sec:dec-latent}). For $N_{\rm lat}=12$ and 20, the VPT
is shorter and decreases at $n=13$, which coincides with a stronger selected regularization
(Table~\smref{tab:dec-factorial} of the SM; Sec.~\ref{sec:dec-bandwidth} examines the input scaling for $N_{\rm lat}=12$).

\subsubsection{Share of the variance}
We decompose the variance of the test VPT over the readouts and the test windows
(Fig.~\ref{fig:dec-factorial}e). The share of a hyperparameter is the part of the variance that is explained by the
mean VPT at each of its values. The interaction of two hyperparameters is the part that is explained by the two
jointly, but not by the sum of their separate effects. The number of qubits, the latent dimension and their interaction
explain approximately 70\% of the variance. The interaction is large because the gain from adding qubits depends on
the latent dimension. The separate shares of the leak rate, the fixed circuit and the seed are small, although they do
not exclude interactions with the other hyperparameters. For
$N_{\rm lat}=8$ and 10 with $n\ge10$, the mean VPTs of the three fixed circuits differ by less than the half-width of
the nominal 95\% confidence interval of the differences (Sec.~\smref{app:res-factorial} of the SM). This is consistent with
their shared quantum encoding, which determines the frequencies of the trigonometric functions of the
input~\cite{schuld2021effect}.

\subsubsection{Stability of the closed loop}
Although the leak rate has a negligible share of the variance, it governs the
stability of the closed loop for the larger latent spaces (Fig.~\ref{fig:dec-factorial}d). For $N_{\rm lat}=8$ and
10, every readout with $n\ge10$ satisfies the stability criterion of Sec.~\ref{sec:details-longterm}. For
$N_{\rm lat}=12$ and 20, most readouts with the smallest leak rate do not, whereas nearly all those with
$\varepsilon=1$ do. The regularization matters as well. For $N_{\rm lat}=12$, the validation VPT is short with weak
regularization and recovers only with a Tikhonov parameter that is several orders of magnitude larger than for
$N_{\rm lat}=8$ and 10 (Fig.~\ref{fig:dec-factorial}c and Table~\smref{tab:dec-factorial} of the SM).

In conclusion, a user should first select the latent dimension (Sec.~\ref{sec:dec-latent}) and then increase the
number of qubits. The choice among the three fixed circuits changes the mean VPT little, whereas the
leak rate and the Tikhonov parameter must be validated for each latent dimension (details in Sec.~\smref{app:res-factorial} of the SM).

\subsection{State preparation}
\label{sec:dec-prep}

Does the initial state of the qubits affect the forecast? Connerty \textit{et al.}~\cite{connerty2026leveraging}
applied a unitary that prepares a Greenberger--Horne--Zeilinger (GHZ) state to a recurrent quantum register. We compare
a random preparation, the GHZ preparation (Sec.~\ref{sec:details-circuits}, Fig.~\ref{fig:circuits}c) and no
preparation. In numerical test C, which contains no closed-loop forecast, the activations vary on average along the
most directions with the random preparation and along the fewest without preparation. Numerical test D changes only
the preparation and keeps the subsequent circuit. The random preparation gives the longest mean VPT, followed by the
GHZ preparation and then no preparation. The GHZ state is therefore not required for this task (details in
Sec.~\smref{app:res-prep} of the SM).

\begin{figure*}[t]
  \centering
  \includegraphics[width=\textwidth]{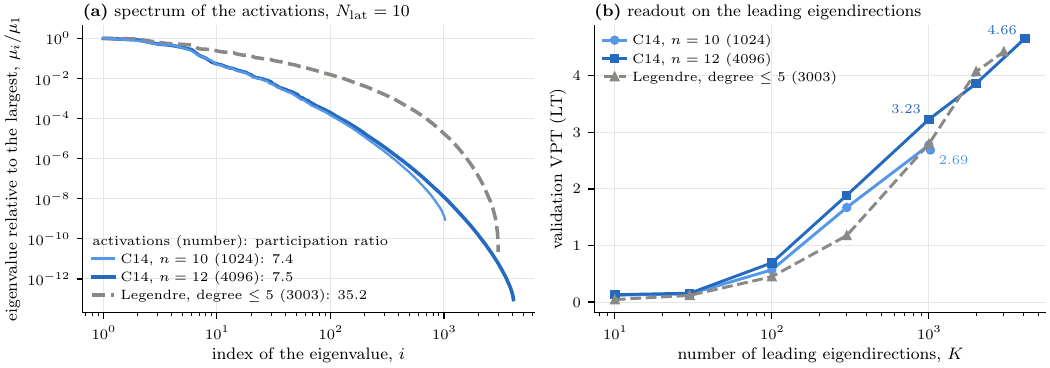}
  \caption{Spectrum of the activations and its role in the forecast, for $N_{\rm lat}=10$ and circuit C14 with $n=10$
  and 12 qubits. Grey: a classical basis, which consists of the products of Legendre polynomials of the latent
  components with total degree of at most 5. (a) Eigenvalues, $\mu_i$, of the covariance matrix of the activations
  on latent states of the training data, normalized by the largest eigenvalue. The legend gives the number of
  activations and the participation ratio (Sec.~\ref{sec:details-circuits}). (b) Validation VPT when the readout is
  restricted to the $K$ leading eigendirections of the matrix $\mathbf{R}\mathbf{R}^{T}$ of
  Eq.~\eqref{eq:ridge}, with the leak rate $\varepsilon=0.1$. The last point of each
  curve employs all the directions. Most of the gain in VPT from 10 to 12 qubits comes from the directions beyond the
  first 1000, which have small eigenvalues.}
  \label{fig:dec-mechanism}
\end{figure*}

\subsection{Spectrum of the activations}
\label{sec:dec-mechanism}

Why does the VPT increase with the number of qubits? The $2^n$ activations are trigonometric polynomials of the
same $N_{\rm lat}$ rotation angles~\cite{schuld2021effect} (Sec.~\ref{sec:details-circuits}). We examine how their
variance is distributed among the directions of their space, and which directions the readout needs. We find that the
variance is concentrated in few directions, but that, in the case that we test, most of the gain in
VPT from 10 to 12 qubits comes from the many directions with small eigenvalues.

The eigenvalues of the covariance matrix of the activations decay over many orders of magnitude, and the
participation ratio remains approximately the same from 10 to 12 qubits, although the number of activations increases
fourfold (Fig.~\ref{fig:dec-mechanism}a). To identify the directions that carry the gain in VPT, we restrict the
readout to the $K$ leading eigendirections (Fig.~\ref{fig:dec-mechanism}b). For this test, the data are integrated with
the time step $\Delta t/16$ and stored every $\Delta t$, and the validation employs 72 windows of 15~LT.
Approximately three quarters of the gain of 12 qubits over 10 qubits comes from the directions beyond the first 1000,
i.e., from the tail of the spectrum (details in Sec.~\smref{app:res-mechanism} of the SM).

In conclusion, in the case that we test, the gain relies on directions with small eigenvalues. Because finite
sampling introduces errors in the activations, we examine its effect in Sec.~\ref{sec:dec-best}.

\subsection{Input scaling}
\label{sec:dec-bandwidth}

Can the quantum encoding lengthen a forecast that is short although the latent space is accurate? The latent spaces with
$N_{\rm lat}=10$ and 12 reconstruct the field and preserve the Lyapunov spectrum with similar accuracy
(Sec.~\ref{sec:dec-latent}), but the VPT is much shorter with $N_{\rm lat}=12$ (Fig.~\ref{fig:dec-factorial}b). In
numerical test S, we vary the input scaling, $s$, of circuit C14, which sets the fraction of a trigonometric period that the
training data span (Sec.~\ref{sec:details-circuits}). We find that the input scaling must be tuned together with the
regularization.

\begin{figure*}[t]
  \centering
  \includegraphics[width=\textwidth]{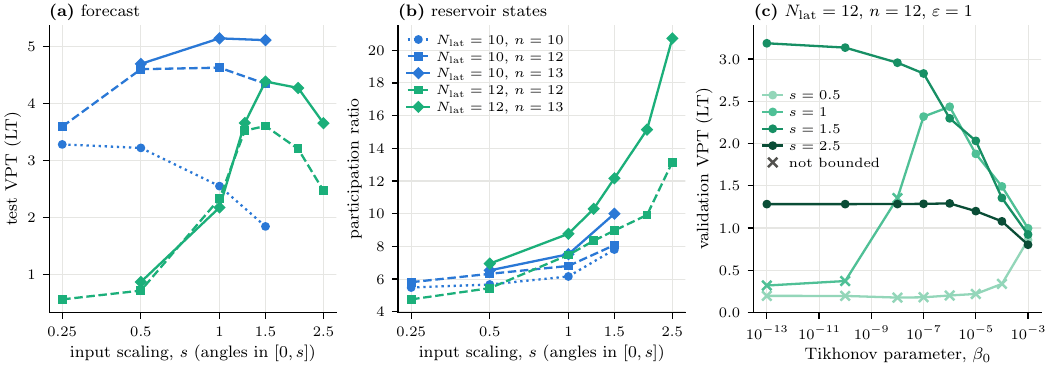}
  \caption{Effect of the input scaling, $s$ (numerical test S, circuit C14). The angles lie in $[0,s]$ on the training
  data. (a) Test VPT of the selected readouts (mean over the seeds). (b) Participation ratio of the reservoir
  states at the selected leak rate. (c) Validation VPT against the Tikhonov parameter, $\beta_0$, for one seed with
  $N_{\rm lat}=12$, $n=12$ and $\varepsilon=1$; crosses mark the readouts whose closed-loop forecast does not remain
  bounded (Sec.~\ref{sec:dec-bandwidth}). For $N_{\rm lat}=12$, increasing the input scaling from 1 to 1.5
  increases the VPT, and, for the seed of panel (c), the forecasts of the weakly regularized readouts become bounded.}
  \label{fig:dec-bandwidth}
\end{figure*}

For $N_{\rm lat}=10$ with $n=12$ and 13, the scaling $s=1$ is close to the optimum
(Fig.~\ref{fig:dec-bandwidth}a). For $N_{\rm lat}=12$, the VPT is longest with $s=1.5$, with
which it approximately doubles with respect to $s=1$ for $n=13$. The participation ratio of the reservoir states
increases with the input scaling (Fig.~\ref{fig:dec-bandwidth}b), i.e., the variance is distributed among more
directions. At a fixed leak rate (Fig.~\ref{fig:dec-bandwidth}c), the forecasts remain bounded for every Tikhonov
parameter with $s=1.5$, and the weakest regularization provides a longer VPT than any regularization with $s=1$. Here,
a forecast of 2000 steps is bounded if its values are finite and fewer than 1\% of the latent values lie outside
$[-0.25,1.25]$.

In conclusion, the input scaling is a hyperparameter that a user should tune together with the Tikhonov parameter and
the leak rate for each latent space (details in Sec.~\smref{app:res-scaling} of the SM).

\begin{figure*}[t]
  \centering
  \includegraphics[width=\textwidth]{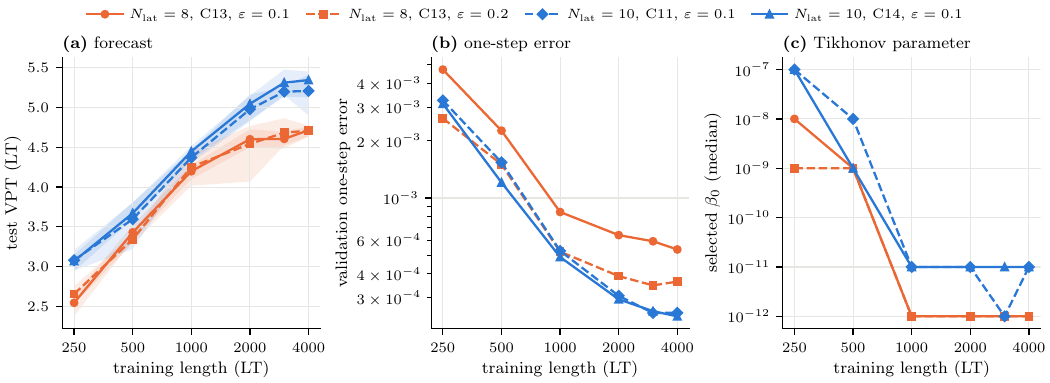}
  \caption{Effect of the length of the training data (numerical test B, $n=13$, five seeds) for two combinations of
  fixed circuit and leak rate, $\varepsilon$, with $N_{\rm lat}=8$, and two with $N_{\rm lat}=10$. (a) Test VPT, capped
  at the numerical horizon (Sec.~\ref{sec:details-protocol}); lines: mean over the seeds; bands: lowest to highest
  seed. (b) One-step validation error of the selected readout (median over the seeds). (c) Selected Tikhonov
  parameter, $\beta_0$ (median over the seeds). The gain in VPT decreases beyond 2000~LT of training data.}
  \label{fig:dec-training}
\end{figure*}

\subsection{Training length}
\label{sec:dec-training}

Does the forecast improve with more training data? We find that more data extend the forecast, with diminishing
gains. In numerical test B, we train the readouts of four combinations of circuit and leak rate from test A
($N_{\rm lat}=8$ and 10 with $n=13$) with 250 to 4000~LT of data
(Appendix~\ref{app:tests}).

From 250 to 2000~LT, the VPT increases by approximately 2~LT, whereas doubling the data again, to 4000~LT, adds at most
0.3~LT (Fig.~\ref{fig:dec-training}a). The one-step validation error follows the same trend
(Fig.~\ref{fig:dec-training}b). With more data, validation selects a weaker regularization
(Fig.~\ref{fig:dec-training}c), which damps the directions with small eigenvalues less
(Sec.~\ref{sec:dec-mechanism}).

In conclusion, for these combinations, whether the small gain beyond the 2000~LT of test A justifies the cost
depends on the application (details in Sec.~\smref{app:res-training} of the SM).

\begin{figure*}[t]
  \centering
  \includegraphics[width=\textwidth]{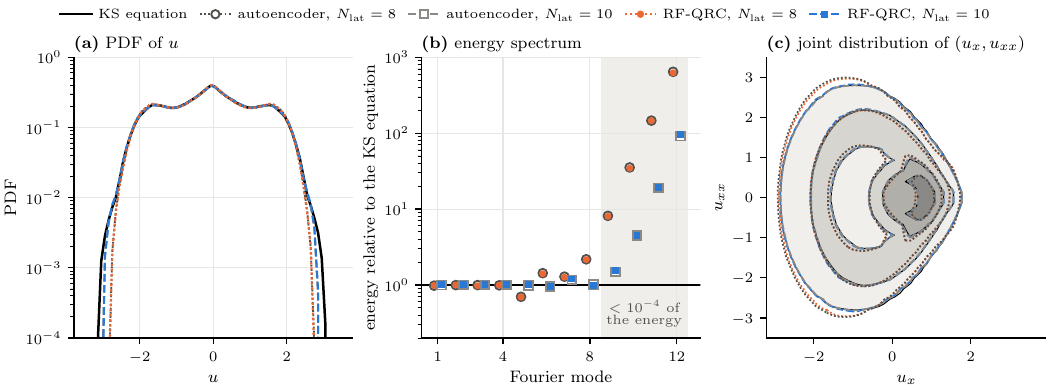}
  \caption{Long-term statistics of the closed-loop forecasts of the RF-QRC with $n=13$ and $\varepsilon=0.1$, for
  $N_{\rm lat}=8$ (circuit C13) and $N_{\rm lat}=10$ (circuit C14), over three seeds and the four long-term forecasts of
  Sec.~\ref{sec:details-longterm}. For illustration, the leak rate is fixed for the three seeds; Figs.~\ref{fig:dec-floors}
  and~\ref{fig:dec-dynamics}a employ the leak rates selected on the validation data. Black: KS equation (test data). Autoencoder: true latent states decoded with
  Eq.~\eqref{eq:meanfix}.
  (a) Probability density function (PDF) of $u$. (b) Energy of each Fourier mode divided by that of the KS equation;
  the shaded modes are excluded from the distance between the spectra. (c) Joint distribution of the spatial derivatives,
  $(u_x,u_{xx})$; contours of the probability per bin at $10^{-4}$, $10^{-3}$, $4\times10^{-3}$ and
  $1.2\times10^{-2}$. The statistics of the RF-QRC follow those of the autoencoder, which deviate from the KS
  equation at the smallest scales.}
  \label{fig:dec-longterm}
\end{figure*}

\begin{figure*}[t]
  \centering
  \includegraphics[width=\textwidth]{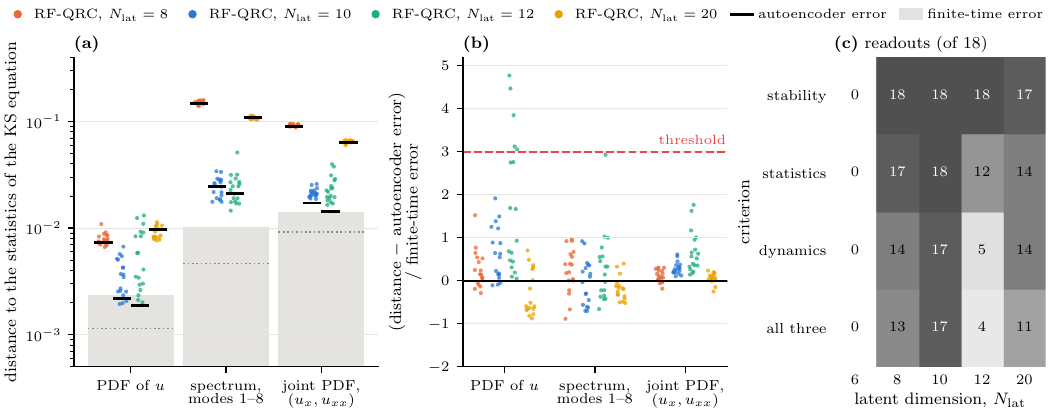}
  \caption{Long-term statistics of the selected readouts of numerical test A with circuits C11, C13 and C14 and
  $n=12$ and 13 (18 readouts for each latent dimension). (a) Distance between the statistics of each forecast and those of the KS equation, for the PDF
  of $u$, the energy spectrum and the joint PDF of $(u_x,u_{xx})$ (Sec.~\ref{sec:details-longterm}); one dot for each
  readout that satisfies the stability criterion (all 18 for $N_{\rm lat}=8$, 10 and 12, and 17 for $N_{\rm lat}=20$).
  The autoencoder error and the finite-time error are the reference
  values of Sec.~\ref{sec:details-longterm}; the dotted line is the mean finite-time error. (b) Distance minus the
  autoencoder error, divided by the finite-time error, for the same stable readouts; dashed line: threshold of the statistics criterion
  (Appendix~\ref{app:thresholds}).
  (c) Number of the 18 selected readouts, stable or not, that satisfy each criterion. The statistics criterion also tests two distances that
  are not shown in (a) and (b). For $N_{\rm lat}=8$, 10 and 20, the distances are close to the autoencoder error.}
  \label{fig:dec-floors}
\end{figure*}

\begin{figure*}[t]
  \centering
  \includegraphics[width=\textwidth]{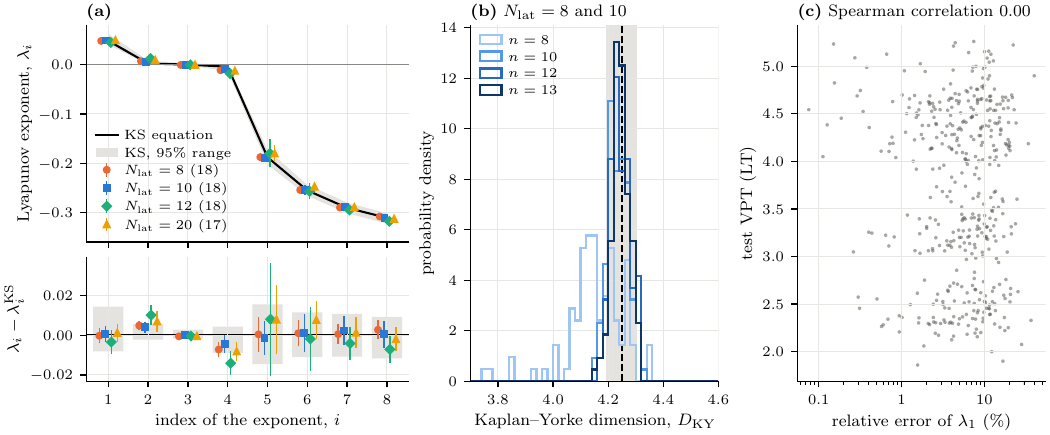}
  \caption{Invariant properties of the closed-loop forecasts (numerical test A, circuits C11, C13 and C14). (a) Top: Lyapunov exponents,
  $\lambda_i$, of the selected readouts with $n=12$ and 13 that satisfy the stability criterion (mean $\pm$ standard
  deviation over the readouts, whose number is in brackets), and of the KS equation with fixed mean,
  $\lambda_i^{\rm KS}$ (black; grey: 95\% range over windows of 1500 time units). Bottom: differences,
  $\lambda_i-\lambda_i^{\rm KS}$. (b) Distribution of the Kaplan--Yorke dimension, $D_{\rm KY}$, of the readouts with
  $N_{\rm lat}=8$ and 10 that satisfy the stability criterion (all leak rates), for $n=8$, 10, 12 and 13; grey:
  95\% range of the KS equation; dashed line: value of the KS equation. (c) Test VPT against the relative error of
  the leading exponent, $\lambda_1$, for the 432 readouts with $N_{\rm lat}=8$ and 10 and $n\ge10$. For
  $N_{\rm lat}=8$ and 10, the mean exponents lie within the 95\% range of the KS equation, and the error of the
  leading exponent has little overall monotonic association with the VPT (Spearman rank correlation in the title).}
  \label{fig:dec-dynamics}
\end{figure*}

\subsection{Long-term statistics and closed-loop dynamics}
\label{sec:dec-longterm}

Beyond the few Lyapunov times of the time-accurate forecast, does the RF-QRC reproduce the
long-term statistics and the invariant properties of the KS equation? We consider the readouts of test A with circuits C11,
C13 and C14 and $n=12$ and 13 that are selected on the validation data, i.e., 18 readouts (trained RF-QRCs) for each
latent dimension, and the three criteria of Sec.~\ref{sec:details-longterm}. We find that, for $N_{\rm lat}=8$ and 10, the errors of the statistics are comparable
to those of the autoencoder, and the leading Lyapunov exponent and the Kaplan--Yorke dimension agree with those of the
KS equation on average over the readouts. For $N_{\rm lat}=12$, and to a lesser extent 20, fewer readouts satisfy the
criteria.

\subsubsection{Statistics}
The PDF of $u$ and the joint distribution of the spatial derivatives of the forecasts overlap those
of the KS equation (Fig.~\ref{fig:dec-longterm}). At the smallest scales, the spectrum of the forecasts differs from
that of the autoencoder by a few percent, whereas both differ from the
spectrum of the KS equation by much more, which suggests that the reconstruction contributes to the small-scale
error. For the stable selected readouts with
$N_{\rm lat}=8$, 10 and 20, the three distances in Fig.~\ref{fig:dec-floors}a,b are below their respective thresholds.
For $N_{\rm lat}=8$ and 20, however, the autoencoder error is much larger
than the finite-time error, so the distances mainly measure the error of the autoencoder. Nearly
all the readouts with $N_{\rm lat}=8$ and 10 satisfy the statistics criterion (Fig.~\ref{fig:dec-floors}c).

\subsubsection{Dynamics}
For each of the two latent dimensions $N_{\rm lat}=8$ and 10, we average the 18 validation-selected
readouts. The mean of each of the eight Lyapunov exponents lies within the 95\% range of the KS equation
(Fig.~\ref{fig:dec-dynamics}a). The mean leading exponent is within approximately 1\% of that of the KS equation,
and the mean Kaplan--Yorke dimension is within 0.5\%. Individual RF-QRCs are typically less accurate: the median
error of the leading exponent is approximately 5\% and 6\%, respectively. For $N_{\rm lat}=12$ and 20, the mean second exponent of
the stable readouts lies above the range. Among the latent spaces with stable readouts, the dynamics criterion is
satisfied least often for $N_{\rm lat}=12$ (Fig.~\ref{fig:dec-floors}c).

With $n=10$, 12 and 13, most readouts have a Kaplan--Yorke dimension inside the 95\% range of the KS equation
(Fig.~\ref{fig:dec-dynamics}b). Across all leak rates, from 10 to 13 qubits, the mean VPT increases, whereas the
median error of the leading exponent stays near 6--7\%, and this error has little overall monotonic association with
the VPT (Fig.~\ref{fig:dec-dynamics}c). The time-accurate forecast and the invariant properties must therefore be assessed
separately.

In conclusion, the averaged invariant properties for $N_{\rm lat}=8$ and 10 agree with those of the KS equation, but
some readouts do not satisfy the dynamics criterion, so a user should check each trained readout (details in
Sec.~\smref{app:res-longterm} of the SM).

\begin{figure*}[t]
  \centering
  \includegraphics[width=\textwidth]{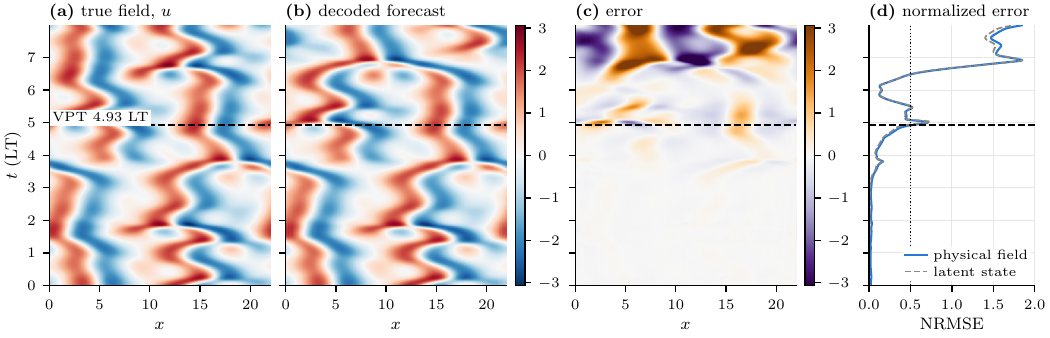}
  \caption{Closed-loop forecast of the KS field by the CAE-RFQRC with $N_{\rm lat}=10$, circuit C14, $n=13$,
  $\varepsilon=0.1$, 4000~LT of training data and seed 3 (numerical test B). The test window is the one whose latent VPT
  is closest to the median latent VPT over the 72 test windows, among the windows whose numerical horizon exceeds the
  VPT by at least 2~LT.
  (a) True field. (b) Decoded forecast with the mean imposed, Eq.~\eqref{eq:meanfix}. (c) Error, i.e., forecast minus
  true field. (d) NRMSE of the physical field with the mean imposed, normalized by $\sigma_u$, and of the latent state,
  Eq.~\eqref{eq:nrmse}; dotted line: threshold of 0.5. The dashed line in all the panels marks the VPT of the physical
  field.}
  \label{fig:dec-best}
\end{figure*}

\subsection{Forecast of the physical field and finite sampling}
\label{sec:dec-best}

What does a forecast of the physical field by the CAE-RFQRC look like, and is the forecast robust to a finite number
of measurements?
We find that the decoded forecast follows the KS field for several Lyapunov times with exact probabilities, but that
the same readout loses accuracy within a fraction of a Lyapunov time with a finite number of measurements. We take the combination of test B with the longest capped test VPT averaged over the seeds,
and its seed with the median capped test VPT (Fig.~\ref{fig:dec-best}).

\subsubsection{Forecast}
The forecast remains accurate for approximately as long in physical space as in latent space.
With 13 qubits and eight or ten latent variables, decoding without imposing the mean reduces the mean VPT by less
than 1.5\%
(test A, Sec.~\smref{app:res-forecast} of the SM).

In the test window of Fig.~\ref{fig:dec-best}, the errors of the physical field, with the
mean imposed, and of the latent state exceed the threshold at nearly the same time (Fig.~\ref{fig:dec-best}d).
This readout satisfies the three criteria of Sec.~\ref{sec:details-longterm}.

\begin{figure}[t]
  \centering
  \includegraphics[width=\columnwidth]{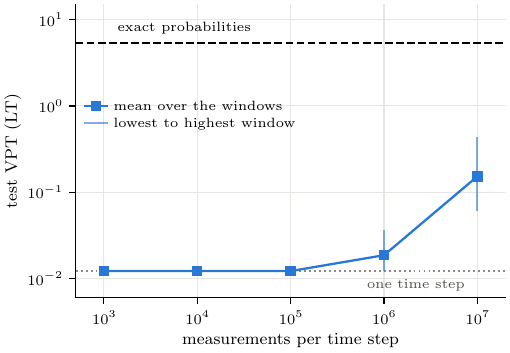}
  \caption{Effect of finite sampling on the forecast of the readout of Fig.~\ref{fig:dec-best}, which is trained on
  exact probabilities. At each time step of the closed loop, the probabilities are replaced by the relative frequencies
  of the measurement outcomes. Markers: test VPT of the latent state, averaged over the 72 test windows, with one
  sampling realization for each window and number of measurements; bars: lowest to highest VPT over the windows. Each
  VPT is capped at the numerical horizon of its window. Dashed line: exact probabilities (same windows and cap); dotted
  line: one time step. For this readout, every number of measurements tested gives a mean VPT shorter than one Lyapunov
  time.}
  \label{fig:dec-sampling}
\end{figure}

\subsubsection{Finite sampling}
We repeat the forecast of the same readout with the probabilities of
Eq.~\eqref{eq:activation} estimated from a finite number of measurements (Fig.~\ref{fig:dec-sampling}). The mean latent VPT stays at one time step for the three lowest numbers of measurements
and reaches 0.15~LT at $10^7$ measurements. The directions with small eigenvalues of Sec.~\ref{sec:dec-mechanism} may
contribute to this sensitivity, but Sec.~\ref{sec:dec-mechanism} examines a different readout.

In conclusion, for this readout, which is trained on exact probabilities, every number of measurements tested gives
less than one Lyapunov time of mean prediction (details in Sec.~\smref{app:res-forecast} of the SM).

\section{Conclusions}
\label{sec:conclusions}

Recurrence-free quantum reservoir computers (RF-QRCs) learn chaotic dynamics from data with few qubits, and only their
linear readout is trained. However, the number of rotations that encode the input in the quantum circuit grows with the
dimension of the system, which makes the direct quantum encoding of a discretized partial differential equation not
computationally ideal. To address this limitation, we introduce the convolutional autoencoded recurrence-free quantum
reservoir computer (CAE-RFQRC). The overarching goal of this paper is to provide a nonlinear strategy
with three steps: the CAE-RFQRC compresses the field onto a low-dimensional latent space with a
convolutional autoencoder, propagates the latent state in time with an RF-QRC, and decodes the forecast to obtain the
physical field. The number of rotations that encode the input therefore depends on the latent dimension, and not on the
number of grid points. When the autoencoder is the identity, the strategy reduces to forecasting the physical state
directly with an RF-QRC.

We test the strategy on the Kuramoto--Sivashinsky equation, and we simulate the quantum circuits exactly. First, a few
latent variables are sufficient to represent the dynamics: all but the smallest latent space preserve the Kaplan--Yorke
dimension of the attractor. The reconstruction error alone is not sufficient to assess a latent space, because, for the autoencoders trained here, the
smallest latent space has a reconstruction error similar to that of the next larger one, but the largest error of the
Kaplan--Yorke dimension. A latent space should therefore be assessed with both the reconstruction error and the
Lyapunov spectrum of the latent dynamics. Second, the time-accurate forecast is mainly determined by the number of
qubits and the latent dimension. For the two latent spaces that give the longest forecasts, the valid prediction time
increases with the number of qubits, up to approximately 5 Lyapunov times on average with 13 qubits, whereas the three
fixed circuits that we test give similar mean valid prediction times. Third, although chaos limits the time-accurate
forecast to a few Lyapunov times, the RF-QRC learns the long-term behaviour. For the same two latent spaces, the
closed-loop forecast reproduces the long-term statistics with errors comparable to those of the autoencoder applied to
the true states. Averaged over the validation-selected RF-QRCs with the two largest numbers of qubits, separately for
each latent space, the leading Lyapunov exponent and the Kaplan--Yorke dimension are within approximately 1\% of those
of the reference solution. Individual errors of the leading exponent are typically larger, so the long-term behaviour
should be checked for each trained RF-QRC.

The analysis is limited by the exact simulation of the quantum circuits. When the probabilities are estimated from a
finite number of measurements during the forecast, the readout that we test, which is trained on exact probabilities,
loses accuracy within a fraction of a Lyapunov time for all the numbers of measurements that we test. In conclusion, with the proposed
nonlinear strategy of compression, propagation and decoding, the CAE-RFQRC extends recurrence-free quantum reservoir
computing from low-dimensional chaotic systems to a chaotic partial differential equation with few qubits.

\section*{Data and code availability}
The data that support the findings of this study are available on Zenodo at \url{https://doi.org/10.5281/zenodo.25668191}.
The code and the trained autoencoders are available on GitHub at \url{https://github.com/LukeMagher/cae-rfqrc}.

\begin{acknowledgments}
Luca Magri acknowledges support from the ERC Starting Grant PhyCo (grant agreement No.~949388).
\end{acknowledgments}

\makeatletter
\let\arx@hangfrom@section\@hangfrom@section
\let\arx@sectioncntformat\@sectioncntformat
\let\arx@thesubsection\thesubsection
\let\arx@thesubsubsection\thesubsubsection
\makeatother
\appendix
\section{Numerical tests}
\label{app:tests}

\begin{figure*}[t]
  \centering
  \includegraphics[width=\textwidth]{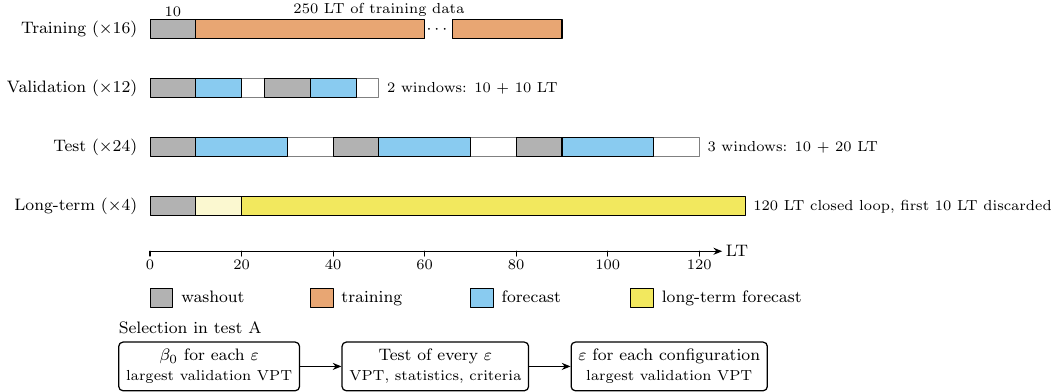}
  \caption{Data for training, validation and testing. Training (16 trajectories): 10~LT of washout and 250~LT of training data each; test A
  employs the first eight, and test B employs the first 1 to 16. Validation (12 trajectories): two windows of 10~LT of
  washout and 10~LT of forecast. Test (24 trajectories): three windows of 10~LT of washout and 20~LT of forecast.
  Long-term forecasts (four): 120~LT of closed loop after the washout; the first 10~LT are discarded. Bottom: selection in
  test A. After training for every Tikhonov parameter and leak rate, the Tikhonov parameter is selected on validation
  data for each leak rate, every leak rate is tested, and the leak rate is selected on validation data. The selection
  in tests S, B and D differs (Sec.~\ref{sec:details-protocol} and Appendix~\ref{app:tests}).}
  \label{fig:protocol}
\end{figure*}

Table~\ref{tab:experiments} lists the five numerical tests, and Fig.~\ref{fig:protocol} shows how we divide the
data. Tests A, S, B and D consist of closed-loop forecasts, which
follow Sec.~\ref{sec:details-protocol}. Test C examines the activations. In every test, a seed sets the random
angles of the circuit (Sec.~\ref{sec:details-circuits}). In tests A, S, B and D, we consider
$\beta_0\in\{10^{-13},10^{-12},\dots,10^{-1}\}$.

\begin{table*}[t]
  \caption{Numerical tests. Circuits C11, C13 and C14, the GHZ-prepared circuit (GHZ), and the same circuit without preparation (no prep.)
  and with a random preparation (random prep.) are defined in Sec.~\ref{sec:details-circuits}; $s$ is
  the input scaling, which is equal to one unless specified. The training length is in LT.}
  \label{tab:experiments}
  \begin{ruledtabular}
  \begin{tabular}{llllllll}
    Test & Purpose & $N_{\rm lat}$ & Circuit & $n$ & $\varepsilon$ & Seeds & Training \\
    \hline
    A & Hyperparameter study & 6, 8, 10, 12, 20 & C11, C13, C14, GHZ & 6, 8, 10--13 & 0.1, 0.2, 0.3, 0.5, 0.7, 1
      & 3 & 2000 \\
    S & Input scaling & 8, 10, 12, 20 & C14; $s=0.25$, 0.5, 1, 1.5 & 10, 12 & 0.02, 0.05, 0.1, 0.3, 1 & 3 & 2000 \\
      & & 8, 10, 12 & C14; $s=1$ & 13 & 0.02, 0.05, 0.1, 0.3, 1 & 3 & 2000 \\
      & & 12 & C14; $s=0.5$, 1.5 & 13 & 0.02, 0.05, 0.1, 0.3, 1 & 3 & 2000 \\
      & & 8, 10 & C14; $s=0.5$, 1.5 & 13 & 0.02, 0.05, 0.1, 0.3, 1 & 2 & 2000 \\
      & & 12 & C14; $s=1.25$, 2, 2.5 & 12, 13 & 0.02, 0.05, 0.1, 0.3, 1 & 3 & 2000 \\
    B & Training length & 8 & C13 & 13 & 0.1, 0.2 & 5 & 250--4000 \\
      & & 10 & C11, C14 & 13 & 0.1 & 5 & 250--4000 \\
    C & Activations & 6, 8, 10, 12, 20 & as A and D & as A & -- & 3 & -- \\
    D & State preparation & 8, 10 & no prep., random prep. & 8, 10, 12 & as A & 3 & 2000 \\
  \end{tabular}
  \end{ruledtabular}
\end{table*}

\subsection{Test A (hyperparameter study)}
We consider all the combinations of latent dimension, circuit, number of qubits
and leak rate of Table~\ref{tab:experiments}, with three seeds. The training data are the first eight training
trajectories. For each latent dimension, circuit, number of qubits and seed, we select the leak rate with the largest
mean validation VPT.

\subsection{Test S (input scaling)}
We vary the input scaling, $s$, of C14. The 137 cases, i.e., combinations of latent dimension, number of qubits, input
scaling and seed, do not form a complete grid (Table~\ref{tab:experiments}). With $n=10$ and 12, we consider
$N_{\rm lat}=8$, 10, 12 and 20 with $s=0.25$, 0.5, 1 and 1.5, with three seeds (96 cases). With $n=13$, we consider only
$N_{\rm lat}=8$, 10 and 12 with $s=0.5$, 1 and 1.5 (23 cases). These combinations have three seeds, except the four
combinations of $N_{\rm lat}=8$ and 10 with $s=0.5$ and 1.5, which have two seeds, i.e., seeds 0 and 1. For
$N_{\rm lat}=12$ with $n=12$ and 13, we also consider $s=1.25$, 2 and 2.5, with three seeds (18 cases). Of the 137
cases, 27 for $N_{\rm lat}=12$ (with $n=13$, or with $s$ from 1.25 to 2.5) were added after $s=1.5$ had lengthened its
VPT.
In this test, the selection of $\beta_0$ also checks the stability of the closed loop on validation data. For
each leak rate, we consider the three values of $\beta_0$ with the largest validation VPT, in this order. For each of
them, we compute two closed-loop forecasts of 40~LT, which start from the first validation windows of two trajectories,
and we discard the first 5~LT. We select the first $\beta_0$ for which both forecasts remain finite and fulfil
condition (b) of the stability criterion (Sec.~\ref{sec:details-longterm}), with the latent statistics of the
validation data as the reference. If no $\beta_0$ fulfils the check, we retain the $\beta_0$ with the largest validation
VPT. We then select the leak rate as in test A, among all the leak rates.

\subsection{Test B (training length)}
For each of $N_{\rm lat}=8$ and 10, we take the two combinations of circuit, number of
qubits and leak rate with the largest validation VPT in test A, averaged over the seeds. We retain both combinations,
without a further selection of the leak rate. For $N_{\rm lat}=8$, the two combinations differ only in the leak rate
(Table~\ref{tab:experiments}). We train them with 250, 500, 1000, 2000, 3000 and 4000~LT of data, which are the first
1, 2, 4, 8, 12 and 16 training trajectories, and with five seeds.

\subsection{Test C (diagnostics of the activations)}
This test contains no closed-loop forecast. For every latent
dimension, number of qubits and seed of test A, we evaluate the six circuits of tests A and D on 400 evenly spaced
inputs from the validation data, and we compute the participation ratio of the activations
(Sec.~\ref{sec:details-circuits}). When a configuration is also part of test A or D, the circuit has the same angles.
The circuits without preparation and with a random preparation are also evaluated for latent dimensions and numbers of
qubits that are not part of test D. Test C also computes other diagnostics, e.g., a one-step prediction by a
readout without memory, which we do not report.

\subsection{Test D (state preparation)}
We repeat test A with the circuits without preparation and with a random preparation for the latent dimensions and the numbers
of qubits of Table~\ref{tab:experiments}. The seeds, the leak rates and the training data are those of test A. We
retain every leak rate, so that each readout can be compared with the readout of the GHZ-prepared circuit in test A
that has the same latent dimension, number of qubits, seed and leak rate.

\subsection{Numerical horizon}
The reference trajectories are themselves numerical solutions. For each test window, we
integrate the equation again from the last state of the washout with the time step $\Delta t/5$, and we compare the
two solutions. The numerical horizon is the first time at which the NRMSE between the two physical fields exceeds 0.5. If the
threshold is not exceeded, we take the length of the window. We compare the two solutions every two time steps. Both
the numerical horizon and the VPT are counted from the first predicted state (Sec.~\smref{app:res-training} of the SM).

\section{Thresholds of the criteria}
\label{app:thresholds}

Condition (b) of the stability criterion requires three properties of each
long-term forecast. First, the Wasserstein-1 distance of each latent component, divided by the standard deviation of the
reference component and averaged over the components, is at most one. Second, the standard deviation of every latent
component is between one half and twice that of the reference. Third, at most 1\% of the latent values lie outside
$[-0.5,1.5]$, whereas the training data lie in $[0,1]$. Condition (c) requires $\lambda_1\le1$ per time unit and
$D_{\rm KY}<8$. The statistics criterion requires that the distance of the latent PDFs is at most twice its finite-time
error, and that each of the four distances of the physical field is at most its autoencoder error plus three times its
finite-time error. These distances are computed over the four long-term forecasts together. For the dynamics criterion, the
percentiles of the 26 reference windows are interpolated linearly, so each interval contains 24 of the 26 windows. The
intervals are $0.0405\le\lambda_1\le0.0629$ per time unit and $4.19\le D_{\rm KY}\le4.30$. We apply the unrounded
percentiles. The bounds are rounded here for display.

\section{Latent Lyapunov exponents}
\label{app:latent-lyapunov}

Algorithm~\ref{alg:latent-lyapunov-benettin} computes the Lyapunov exponents of the dynamics in the latent space, which
we compare with those of the Kuramoto--Sivashinsky (KS) equation in Sec.~\ref{sec:dec-latent}. The algorithm follows a
trajectory of the KS equation and measures the growth of latent perturbations, which are decoded, propagated by the KS
equation and compressed again. Let $\Phi_T$ denote the numerical flow of the KS equation over $T=20$ time units. Let
$\tilde{\mathcal{E}}$ and $\tilde{\mathcal{D}}$ denote the encoder and the decoder without the scaling of the latent
components of Sec.~\ref{sec:details-cae}, and with the division and the multiplication by $u_{\max}$, respectively. We
compute the Jacobian--vector products of the two networks, $\mathbf{J}_{\tilde{\mathcal{E}}}$ and
$\mathbf{J}_{\tilde{\mathcal{D}}}$, by forward-mode automatic differentiation in double precision. We approximate the
derivative of $\Phi_T$ by a central difference. We propagate the decoded perturbations without projecting out their
spatial means, whereas the reference of the KS equation with fixed mean in Sec.~\ref{sec:details-longterm} applies this
projection.

\begin{algorithm}[H]
\caption{Lyapunov exponents in the latent space}
\label{alg:latent-lyapunov-benettin}
\begin{algorithmic}[1]
\Require KS flow $\Phi_T$, encoder $\tilde{\mathcal{E}}$, decoder $\tilde{\mathcal{D}}$
\State Advance the KS solution for 2000 time units to obtain $\mathbf u$
\State $m\gets\min(12,N_{\rm lat})$, $M\gets1000$
\State $\mathbf Q\gets[\mathbf e_1,\ldots,\mathbf e_m]$ in $\mathbb R^{N_{\rm lat}\times m}$
\State $a_j\gets 0$ for $j=1,\ldots,m$
\For{$k=1,\ldots,M$}
  \State $\mathbf z\gets\tilde{\mathcal{E}}(\mathbf u)$ and $\mathbf u_{\rm next}\gets\Phi_T(\mathbf u)$
  \For{$j=1,\ldots,m$}
    \State $\mathbf d_j\gets\mathbf{J}_{\tilde{\mathcal{D}}}(\mathbf z)\,\mathbf q_j$ for column $\mathbf q_j$ of $\mathbf Q$
    \State $c_j\gets 10^{-6}\|\mathbf u\|_2/\max(\|\mathbf d_j\|_2,10^{-300})$
    \State $\mathbf u_j^{\pm}\gets\Phi_T(\mathbf u\pm c_j\mathbf d_j)$
    \State $\mathbf v_j\gets\mathbf{J}_{\tilde{\mathcal{E}}}(\mathbf u_{\rm next})\,(\mathbf u_j^+-\mathbf u_j^-)/(2c_j)$
  \EndFor
  \State Compute the QR factorization $[\mathbf v_1,\ldots,\mathbf v_m]=\mathbf Q\mathbf T$, in which $\mathbf Q$ has
  orthonormal columns and $\mathbf T$ is upper triangular with $T_{jj}>0$
  \State $a_j\gets a_j+\ln T_{jj}$ for $j=1,\ldots,m$
  \State $\mathbf u\gets\mathbf u_{\rm next}$
\EndFor
\State \Return $\lambda_j=a_j/(MT)$ for $j=1,\ldots,m$
\end{algorithmic}
\end{algorithm}

\bibliographystyle{apsrev4-2}
\bibliography{references}

\clearpage
\makeatletter
\let\@hangfrom@section\arx@hangfrom@section
\let\@sectioncntformat\arx@sectioncntformat
\let\thesubsection\arx@thesubsection
\let\thesubsubsection\arx@thesubsubsection
\def\theequation@prefix{S}
\makeatother
\setcounter{section}{0}
\setcounter{table}{0}
\setcounter{figure}{0}
\setcounter{equation}{0}
\renewcommand{\thesection}{S\arabic{section}}
\renewcommand{\thetable}{S\arabic{table}}
\renewcommand{\thefigure}{S\arabic{figure}}
\renewcommand{\theHsection}{SM.\arabic{section}}
\renewcommand{\theHtable}{SM.\arabic{table}}
\renewcommand{\theHfigure}{SM.\arabic{figure}}
\renewcommand{\theHequation}{SM.\arabic{equation}}
\onecolumngrid
\begin{center}
\textbf{\large Supplemental Material}
\end{center}
\twocolumngrid

This Supplemental Material contains the details of the quantum circuits (Sec.~\ref{app:circuits}), of the long-term
statistics (Sec.~\ref{app:statistics}) and of the results (Secs.~\ref{app:res-data}--\ref{app:res-forecast}). The
sections, equations, figures, tables, appendices and the algorithm that are cited without the prefix S are those of
the paper, and the reference numbers are those of the reference list of the paper. The symbols and the acronyms are defined in the
paper.

\section{Details of the quantum circuits}
\label{app:circuits}

\subsection{Quantum encoding}
In each layer of the quantum encoding, $U(\mathbf{y})$, the CNOT gates act on every pair of qubits in
lexicographic order, with the control on the qubit of lower index. The quantum encoding contains $2N_{\rm lat}$ rotations,
$\min(N_{\rm lat},n)$ Hadamard gates and $n(n-1)$ CNOT gates.

\subsection{Fixed block}
Table~\ref{tab:circuits} lists the number of parametrized gates and the depth of the fixed block,
$V(\boldsymbol{\alpha})$, of C11, C13 and C14.

\begin{table}[!htb]
  \caption{Number of parametrized gates and depth of the fixed block, $V(\boldsymbol{\alpha})$, without the quantum encoding,
  $U(\mathbf{y})$. The depth is the number of layers of gates when gates on disjoint qubits are applied in parallel. For
  $n=12$, C13 and C14 have fewer gates than for $n=11$ because the ring at distance three has $n/3$ gates when $n$ is a
  multiple of three.}
  \label{tab:circuits}
  \begin{ruledtabular}
  \begin{tabular}{ccccc}
    & \multicolumn{2}{c}{C11} & \multicolumn{2}{c}{C13, C14} \\
    $n$ & Gates & Depth & Gates & Depth \\
    \hline
    6  & 100 & 30 & 80  & 40 \\
    8  & 140 & 30 & 128 & 72 \\
    10 & 180 & 30 & 160 & 88 \\
    11 & 200 & 30 & 176 & 96 \\
    12 & 220 & 30 & 160 & 72 \\
    13 & 240 & 30 & 208 & 112 \\
  \end{tabular}
  \end{ruledtabular}
\end{table}

\subsection{GHZ-prepared circuit}
After the preparation of the GHZ state, the GHZ-prepared circuit applies three blocks
(Fig.~\ref{fig:circuits}c). Each block has three parts. First, every qubit receives three Euler rotations,
each of the form $R_Z R_X R_Z$ (denoted $R$ in Fig.~\ref{fig:circuits}c). Second, disjoint pairs of neighbouring qubits receive a controlled-$R_Y$ gate between the first and the
second Euler rotation, and a controlled-$R_X$ gate between the second and the third. With odd $n$, the last qubit is
not paired. We choose this order for the paired gates. Third, a cascade of controlled-$R_Z$ gates connects neighbouring
qubits. Each rotation angle is a weighted sum of the latent components plus an offset. The weights and offsets are
drawn once and kept fixed. Following
Ref.~\cite{connerty2026leveraging}, the weights that multiply $\mathbf{y}$ are drawn from
$\mathcal{U}(-\pi/C,\pi/C)$ for the Euler rotations and from $\mathcal{U}(0,\pi/C)$ for the controlled rotations, where
$C=3N_{\rm lat}$, and the offsets are drawn from $\mathcal{U}(-\pi/6,\pi/6)$. The weights therefore depend on
$N_{\rm lat}$. The random preparation has two layers of $R_Z R_Y R_Z$ rotations with angles from
$\mathcal{U}(0,2\pi)$. In each layer, CNOT gates follow the rotations, first on the pairs $(1,2),(3,4),\ldots$ and then
on the pairs $(2,3),(4,5),\ldots$.

\section{Details of the long-term statistics}
\label{app:statistics}

For the statistics of the physical field, we take every
fourth time step of the reference and every second time step of the forecasts. For the finite-time error, we take every
second time step of each group of trajectories. For the autoencoder error, we take every fourth time step of the
decoded test data, which we decode with Eq.~\eqref{eq:meanfix}. For the latent PDFs, we take every time step of the
reference, of the groups of trajectories and of the forecasts. The latent PDFs have no autoencoder error, because they
do not involve the decoder.

\subsection{One-dimensional PDFs}
We compute the Wasserstein-1 distance from the quantile functions of the two samples on
1000 levels, and we divide it by the standard deviation of the reference. For the latent components, we average the
normalized distances over the components.

\subsection{Energy spectrum}
The spectrum is the time average of the squared modulus of the Fourier coefficients of $u$. The
distance is the root-mean-square, over the Fourier modes 1--8, of $\log_{10}$ of the ratio of the two spectra. In the
test data, modes 1--8 contain more than 99.99\% of the energy of modes 1--16.

\subsection{Joint PDF of the derivatives}
We compute $u_x$ and $u_{xx}$ from the Fourier modes 1--10. In the test data, the
modes above 10 contribute less than 0.02\% of the variance of $u_{xx}$. The joint PDF is a histogram on $40\times40$
bins, which span the 0.2\% to 99.8\% quantiles of the reference. The distance is the Hellinger distance.

\section{Data of the Kuramoto--Sivashinsky equation}
\label{app:res-data}

The time integration follows Ref.~\cite{kassam2005fourth} with 16 contour points, in double precision and without
dealiasing. We store the snapshots in single precision, whose spacing near unity, approximately $10^{-7}$, is much
smaller than the reconstruction error of the autoencoder. Each initial condition has an independent standard normal value at every grid point. The KS equation
conserves the spatial mean of the initial condition. Before each snapshot is stored, we apply
Eq.~\eqref{eq:galilean} exactly: we shift the phases of its Fourier coefficients and add $c_{\rm ref}-c$ to the field.
The reference mean is $c_{\rm ref}=-0.0408$, which is the spatial mean of the initial condition that is generated with
seed 1 in the code. This trajectory is excluded from the training, validation and test data. The training trajectories have 260~LT each (10~LT of washout and 250~LT of training
data), the validation trajectories have 50~LT, and the test trajectories have 120~LT. The root-mean-square of $u$ over
the training data is $\sigma_u=1.189$. The parameters of the simulation specify a nominal leading exponent of 0.04833
per time unit. The integer part of $1/(\lambda_1\Delta t)$ is 82 with either this value or the leading exponent of the
KS equation with fixed mean (Table~\ref{tab:dec-lyap}).

\section{Latent spaces}
\label{app:res-latent}

\subsection{Reconstruction}
We compress and decode every 25th snapshot of the 24 test trajectories. The offset of the
decoded field, divided by $\sigma_u$, is $-0.006$, 0.037, 0.078, 0.076 and 0.038 for $N_{\rm lat}=6$, 8, 10, 12 and
20, respectively. Imposing the mean with Eq.~\eqref{eq:meanfix} removes 3\%, 23\%, 92\%, 93\% and 40\% of the
mean-square error, respectively.

\subsection{Reference spectra}
We compute the Lyapunov spectrum of the KS equation with the method of Benettin \textit{et
al.}~\cite{benettin1980lyapunov,benettin1980lyapunov2}. The tangent vectors are advanced with finite differences of the
solver, and they are re-orthonormalized every 20 time units. We average the exponents over
$4\times10^4$ time units. The spectrum of the full state has a neutral direction that is associated with changes
of the conserved mean, and it gives $D_{\rm KY}=5.25$ (Table~\ref{tab:dec-lyap}). Edson \textit{et al.}\ reported
5.198~\cite{edson2019lyapunov}. Because the data have a fixed spatial mean, we also compute the spectrum with the mean
removed from every perturbation, which gives $D_{\rm KY}=4.25$. This spectrum of the KS equation with fixed mean is the
reference for the latent dynamics and for the closed-loop forecasts. Cvitanovi\'c \textit{et al.}~\cite{cvitanovic2010state} (Table~\ref{tab:dec-lyap}) and Ding \textit{et
al.}~\cite{ding2016estimating} also imposed zero mean.

\subsection{Latent spectra}
The spectrum of the latent dynamics is computed with
Algorithm~\ref{alg:latent-lyapunov-benettin} over $2\times10^4$ time units. The half-width of the 95\%
confidence interval of the leading exponent is 3.0\% for the KS equation, and from 4.2\% to 5.6\% for the latent
dynamics. We express all half-widths relative to the leading exponent of the KS equation. The errors of the leading
exponent for $N_{\rm lat}=6$ and 8 exceed the half-width of the KS estimate, but the KS value lies within the interval
of every latent estimate. The latent algorithm does not remove the mean of the decoded perturbations, whereas the
reference spectrum of the KS equation with fixed mean does. For $N_{\rm lat}=10$ and 12, exponents 5--8 agree with those of the KS equation within 2\%. For
$N_{\rm lat}=8$ and 20, the magnitude of the sixth exponent is smaller by 9.2\% and 15.8\%, respectively. The second
and the fourth exponents, which are close to zero, differ from those of the KS equation for every latent dimension
(Fig.~\ref{fig:dec-latent}b, bottom).

\begin{table}[htb]
\caption{Leading Lyapunov exponents, $\lambda_i$ (per time unit), and Kaplan--Yorke dimension, $D_{\rm KY}$, of the KS
equation (top) and of the latent dynamics for each latent dimension, $N_{\rm lat}$ (bottom). The half-widths of the
95\% confidence intervals of the displayed exponents, which are estimated with the method of batch means, are below
$0.0045$ (KS equation) and $0.006$ (latent dynamics). The $D_{\rm KY}$ of Ref.~\cite{cvitanovic2010state} is computed
here from their exponents.}
\label{tab:dec-lyap}
\begin{ruledtabular}
\begin{tabular}{lccc}
 & KS, full state & KS, fixed mean & Ref.~\cite{cvitanovic2010state} \\
\hline
 $\lambda_1$ & 0.0485 & 0.0486 & 0.048 \\
 $\lambda_2$ & 0.0025 & 0.0024 & 0 \\
 $\lambda_3$ & 0.0003 & 0.0002 & 0 \\
 $\lambda_4$ & $-0.0003$ & $-0.0042$ & $-0.003$ \\
 $\lambda_5$ & $-0.0040$ & $-0.188$ & $-0.189$ \\
 $\lambda_6$ & $-0.188$ & $-0.255$ & $-0.256$ \\
 $\lambda_7$ & $-0.256$ & $-0.291$ & $-0.290$ \\
 $\lambda_8$ & $-0.291$ & $-0.311$ & $-0.310$ \\
 $D_{\rm KY}$ & 5.25 & 4.25 & 4.24 \\
\end{tabular}
\end{ruledtabular}
\vspace{0.6\baselineskip}
\begin{ruledtabular}
\begin{tabular}{lccccc}
 & $N_{\rm lat}=6$ & 8 & 10 & 12 & 20 \\
\hline
 $\lambda_1$ & 0.0503 & 0.0509 & 0.0488 & 0.0484 & 0.0482 \\
 $\lambda_2$ & 0.0174 & 0.0158 & 0.0114 & 0.0110 & 0.0137 \\
 $\lambda_3$ & $-0.0042$ & $-0.0010$ & 0.0001 & 0.0006 & $-0.0002$ \\
 $\lambda_4$ & $-0.0352$ & $-0.0241$ & $-0.0159$ & $-0.0151$ & $-0.0202$ \\
 $\lambda_5$ & $-0.175$ & $-0.176$ & $-0.187$ & $-0.188$ & $-0.171$ \\
 $\lambda_6$ & $-0.269$ & $-0.232$ & $-0.256$ & $-0.256$ & $-0.215$ \\
 $\lambda_7$ & -- & $-0.278$ & $-0.288$ & $-0.287$ & $-0.262$ \\
 $\lambda_8$ & -- & $-0.324$ & $-0.313$ & $-0.305$ & $-0.296$ \\
 $D_{\rm KY}$ & 4.16 & 4.24 & 4.24 & 4.24 & 4.24 \\
\end{tabular}
\end{ruledtabular}
\end{table}

\section{Hyperparameter study}
\label{app:res-factorial}

\begin{table}[htb]
\caption{Selected readouts of numerical test A with $n=12$ and 13 qubits (circuits C11, C13 and C14 and three seeds,
i.e., nine readouts for each entry). Number of readouts that satisfy the three criteria of
Sec.~\ref{sec:details-longterm}, and medians of the selected Tikhonov parameter, $\beta_0$, and leak rate,
$\varepsilon$. Each entry is given for $n=12$ / 13.}
\label{tab:dec-factorial}
\begin{ruledtabular}
\begin{tabular}{lccc}
 & Readouts that satisfy & Median $\beta_0$ & Median $\varepsilon$ \\
 $N_{\rm lat}$ & the three criteria (of 9) & & \\
\hline
6  & 0 / 0 & $10^{-12}$ / $10^{-12}$ & 0.7 / 0.7 \\
8  & 6 / 7 & $10^{-12}$ / $10^{-12}$ & 0.1 / 0.1 \\
10 & 8 / 9 & $10^{-10}$ / $10^{-10}$ & 0.1 / 0.1 \\
12 & 3 / 1 & $10^{-6}$ / $10^{-4}$ & 1 / 1 \\
20 & 7 / 4 & $10^{-8}$ / $10^{-7}$ & 0.7 / 1 \\
\end{tabular}
\end{ruledtabular}
\end{table}

\subsection{Readouts}
With the fixed circuits C11, C13 and C14, test A contains 1620 readouts
(Table~\ref{tab:experiments}). We keep the unstable readouts in the analysis, because discarding them would bias the
averages towards the combinations that happen to remain stable.

\subsection{One-step error}
For $N_{\rm lat}=10$, the median one-step validation error of the selected readouts decreases
from $5.3\times10^{-3}$ with $n=10$ to $2.9\times10^{-4}$ with $n=13$. With $n=12$, the median one-step validation
errors are $8.1\times10^{-4}$, $6.4\times10^{-4}$ and $5.8\times10^{-4}$ for $N_{\rm lat}=8$, 10 and 12, respectively.

\subsection{Fixed circuit}
We compare the selected readouts of the three circuits for the same latent dimension, number of
qubits, seed and test windows, for $N_{\rm lat}=8$ and 10 with $n\ge10$. The mean VPTs of C13 and C14 exceed that of
C11 by 0.02 and 0.03~LT, respectively. The half-widths of the 95\% confidence intervals of the three pairwise
differences are from 0.08 to 0.09~LT. We compute them as 1.96 times the standard error of the 24 paired differences.
The two latent dimensions share the random angles of each circuit family, number of qubits and seed, so the 24
differences are not independent. When we first average over the two latent dimensions, the half-widths are from 0.08
to 0.10~LT. These intervals are therefore nominal.

\subsection{Leak rate}
Over the 1620 readouts, the mean VPT varies by 0.16~LT across the leak rates. For $N_{\rm lat}=8$
and 10, validation selects $\varepsilon=0.1$ for 26 of the 36 readouts with $n\ge12$. For $N_{\rm lat}=12$ and 20,
validation selects $\varepsilon=1$ or 0.7 for 35 of the 36 readouts with $n\ge12$.

\subsection{Regularization and stability}
The weights of the unstable readouts are large. For example, for
$N_{\rm lat}=12$, C14, $n=12$, seed 0 and $\varepsilon=1$, the readout with the smallest $\beta_0$ has a Frobenius
norm $\|\mathbf{W}_{\rm out}\|_F\approx8.7\times10^3$ and a validation VPT of 0.3~LT. With $\beta_0=10^{-6}$, the norm
decreases to $1.2\times10^3$, and the VPT increases to 2.4~LT. The latent space with $N_{\rm lat}=20$ behaves in the
same way with $n=13$, with a validation VPT of 0.8~LT for $\beta_0=10^{-13}$ and 3.7~LT for $\beta_0=10^{-7}$, averaged over C11, C13 and
C14 and the three seeds at the selected leak rates (result not shown). For $N_{\rm lat}=12$, the 18 selected readouts with $n=12$ and 13 have $\beta_0$
from $10^{-7}$ to $10^{-4}$. With $\varepsilon=0.1$, only one of the 18 corresponding readouts satisfies the stability
criterion.

\subsection{Three criteria}
Over all the leak rates of C11, C13 and C14 in test A (324 readouts for each latent
dimension), 60\% of the readouts satisfy
the three criteria for $N_{\rm lat}=8$, 53\% for $N_{\rm lat}=10$, 27\% for $N_{\rm lat}=20$, 7\% for $N_{\rm lat}=12$
and none for $N_{\rm lat}=6$.

\section{State preparation}
\label{app:res-prep}

We compare the GHZ-prepared circuit with the same circuit
without state preparation and with a random preparation (Sec.~\ref{sec:details-circuits}).

\subsection{Comparison with C11, C13 and C14}
In numerical test A with $N_{\rm lat}=10$ and $n=13$, the mean test VPT of
the GHZ-prepared circuit is 3.88~LT over three seeds, against 4.99--5.15~LT for C11, C13 and C14. With $n=12$, the GHZ-prepared circuit gives
3.67 and 4.05~LT for $N_{\rm lat}=8$ and 10, against 4.29--4.67~LT. The difference depends on the latent dimension and
on the number of qubits. With $N_{\rm lat}=12$ and 20 and $n=12$ and 13, the GHZ-prepared circuit gives 0.40--0.58~LT, against
2.11--3.76~LT for the other three circuits, and only 3 of 12 and 0 of 12 of its selected readouts with $n\ge10$
satisfy the stability criterion, respectively. With $N_{\rm lat}=10$ and $n=8$, for which all four circuits give less
than 1~LT, the GHZ-prepared circuit gives 0.99~LT, against 0.86--0.94~LT.

\subsection{Participation ratio}
In numerical test C, we compare the participation ratios of the instantaneous activations with $n=13$. On average over the five latent dimensions and three seeds, the participation ratio is 7.20, 7.55 and 7.62
for C11, C13 and C14, respectively, and 3.60, 3.09 and 4.87 for the GHZ-prepared circuit, the circuit without
preparation and the circuit with a random preparation, respectively. The ordering of the three preparations is the
same as that of the mean VPT in test D, but this comparison alone cannot isolate the effect of the state preparation on
the forecast.

\subsection{Effect of the preparation}
In numerical test D, we change only the preparation before the three
input-dependent blocks. We pair each readout of the circuits without preparation and with a random preparation with the readout of the
GHZ-prepared circuit in test A that
has the same latent dimension (8 or 10), number of qubits (8, 10 or 12), seed and leak rate, which gives 108 pairs for
each circuit. Each readout retains the Tikhonov parameter that is selected on the validation data. Over the 72 test
windows, the mean VPT is 2.31~LT with the GHZ preparation, 1.61~LT without preparation and 2.65~LT with the random
preparation. The numbers of readouts that satisfy the three criteria are 57, 47 and 72 out of 108, respectively. We
average the paired differences for each window, and we resample the 72 window means 2000 times. The 95\% bootstrap
confidence intervals of the change with respect to the GHZ preparation are $[-0.76,-0.64]$~LT without preparation and
$[0.29,0.39]$~LT with the random preparation.

\section{Spectrum of the activations}
\label{app:res-mechanism}

\subsection{Covariance of the activations}
We compute the eigenvalues, $\mu_i$, of the covariance matrix of the $2^n$
activations over 20\,504 latent states from the first four training trajectories, i.e., every fourth state after the
washout ($N_{\rm lat}=10$, C14, seed 0). For $n=10$, the eigenvalues at indices 65, 285 and 1000 are
$5.5\times10^{-4}$, $2.8\times10^{-6}$ and $1.5\times10^{-9}$ of the largest, respectively. The classical basis has 3003
products of Legendre polynomials. For comparison, the participation ratio of the reservoir states of the selected
readouts of C11, C13 and C14 in test A ranges from 5.6 to 9.6 for $N_{\rm lat}=8$ to 20 with $n\ge10$.

\subsection{Selected regularization}
The selected Tikhonov parameter decreases as the number of qubits increases. The
median $\beta_0$ decreases from $10^{-9}$ with $n=10$ to $10^{-12}$ with $n=12$ and 13 for $N_{\rm lat}=8$, and from
$10^{-8}$ to $10^{-10}$ for $N_{\rm lat}=10$. With $n=13$, the $\beta_0$ that maximizes the validation VPT is within a
factor of 100 of the $\beta_0$ that minimizes the one-step error for $N_{\rm lat}=8$ and 10, whereas it is $10^7$ and
$10^4$ times larger for $N_{\rm lat}=12$ and 20, respectively (median over the selected readouts). This is consistent
with the instability of the closed loop for $N_{\rm lat}=12$ and 20 (Sec.~\ref{sec:dec-factorial}).

\subsection{Readout on the leading eigendirections}
We take the circuits and the random angles of test A with
$N_{\rm lat}=10$, C14, $n=10$ and 12, and seed 0, with $\varepsilon=0.1$. We choose $N_{\rm lat}=10$ because all its
readouts with $n\ge10$ satisfy the stability criterion, and the selected regularization is weak. This test employs data
that are integrated with the time step $\Delta t/16$ and stored every $\Delta t$, with 72 validation windows of 15~LT.
We restrict the readout to the $K$ leading eigendirections of $\mathbf{R}\mathbf{R}^{T}$, with
$K\in\{10,30,100,300,1000,2000\}$ up to the number of available directions, and then to all the directions. For each
$K$, we select $\beta_0$ from $\{10^{-14},10^{-12},10^{-10},10^{-8}\}$ with the validation VPT, and we test the readout
once on the 72 test windows.

With all the directions, $n=12$ outperforms $n=10$ by 1.97~LT on the validation data (1.96~LT on the test data). With
$K=1000$, the difference is 0.45~LT (0.40~LT on the test data), and with $K=100$ and 300, the validation differences
are 0.12 and 0.22~LT. The difference therefore increases by 1.52~LT between $K=1000$ and all the directions, which is
77\% of the difference with all the directions. For $n=12$, with the selected $\beta_0$ at each $K$, increasing $K$ from 1000 to
4096 adds 1.43~LT, and increasing $K$ from 2000 to 4096 adds 0.80~LT. At fixed $\beta_0$, the gain from $K=1000$ to 4096 is
positive for each of the four values, and it is smallest, 0.80~LT, for the strongest regularization, $\beta_0=10^{-8}$.
For $n=10$, adding the last 24 directions, from $K=1000$ to 1024, reduces the validation VPT for each $\beta_0$. For $n=12$, the eigenvalues of $\mathbf{R}\mathbf{R}^{T}$ at indices 1000 and
4096 are approximately $2\times10^{-10}$ and $2\times10^{-15}$ of the largest. At index 2000, the eigenvalue relative
to the largest is $3\times10^{-8}$ for the Legendre basis and $3\times10^{-12}$ for the circuit. We check the stability
separately on the first 24 validation windows with closed-loop forecasts of 30~LT, of which we discard the first 5~LT.
For $K\ge100$, the forecasts of the circuit with the selected and with the smallest $\beta_0$ fulfil conditions (a) and
(b) of the stability criterion (Sec.~\ref{sec:details-longterm}).

\section{Input scaling}
\label{app:res-scaling}

\subsection{Selection}
For each seed and number of qubits, we retain the fixed block of $s=1$. The Tikhonov parameter and
the leak rate are selected as described in Appendix~\ref{app:tests}, and the same test windows enter each comparison.
With $n=13$, the scalings $s=0.5$ and 1.5 have two seeds for $N_{\rm lat}=8$ and 10 (Appendix~\ref{app:tests}), so the
means over the available seeds are not fully paired. For $N_{\rm lat}=10$ and $n=13$, the means over the two common seeds are 5.09~LT with $s=1$ and 5.11~LT
with $s=1.5$. The data therefore do not resolve a preference between these two scalings.

\subsection{Latent space with $N_{\rm lat}=12$}
With $n=12$, as $s$ increases from 1 to 1.5, the geometric mean of the
selected $\beta_0$ decreases from $10^{-5.7}$ to $10^{-8.7}$, and the selected leak rate decreases from 1 to 0.3 for
all three seeds. All three selected readouts satisfy the stability criterion with both scalings, for $n=12$ and 13.
The number of readouts that satisfy the three criteria increases from one to three with $n=12$, and from zero to two
with $n=13$. Because the selected leak rate varies with $s$, the participation ratio of
Fig.~\ref{fig:dec-bandwidth}b reflects both the quantum encoding and the average of Eq.~\eqref{eq:leaky}.

\subsection{Regularization at a fixed leak rate}
Figure~\ref{fig:dec-bandwidth}c is a separate calculation for
$N_{\rm lat}=12$, $n=12$ and seed 0. We consider $\beta_0\in\{10^{-13},10^{-10},10^{-8},10^{-7},\dots,10^{-3}\}$,
$\varepsilon\in\{0.1,0.3,1\}$ and $s\in\{0.5,1,1.5,2.5\}$, i.e., 96 closed loops. After the first test washout, we
compute 16 Lyapunov exponents over 2000 steps, after discarding 400 steps. We also check whether a separate forecast of
2000 steps remains bounded, i.e., whether its values are finite and fewer than 1\% of the latent values lie outside
$[-0.25,1.25]$. This check differs from the stability criterion of Sec.~\ref{sec:details-longterm}. With
$\beta_0=10^{-13}$ and $\varepsilon=1$, increasing $s$ from 1 to 1.5 reduces $\|\mathbf W_{\rm out}\|_F$ from
$8.7\times10^3$ to $3.7\times10^3$. With $s=1.5$ and the same leak rate, the leading exponent ranges from 0.041 to 0.059 over the eight values
of $\beta_0$, and the fifth exponent from $-0.270$ to $-0.169$. With $s=2.5$, the eight forecasts are also bounded, but
the leading exponent ranges from 0.034 to 0.075. For this diagnostic, we form the 95\% range of the KS equation over
windows of the same 500 time units, $\lambda_1=0.035$--0.066. With $s=2.5$ and $\varepsilon=1$, four of the eight bounded forecasts have a
leading exponent outside this range. A bounded forecast can therefore have a leading exponent outside the 95\% range of
the KS equation.

\section{Training length}
\label{app:res-training}

The Tikhonov parameter is
selected again on the validation data for every training length, and we keep all the 120 readouts. For
$N_{\rm lat}=10$ with 3000 and 4000~LT of data, from 25\% to 30\% of the forecasts reach the numerical horizon, against
16--19\% with 2000~LT, which is why we cap the VPT. Both the VPT and the numerical horizon are counted from the first
predicted state, and a forecast reaches the horizon if its VPT is at least the horizon.

\subsection{Forecast}
From 250 to 2000~LT, the VPT, averaged over the five seeds, increases by 1.9 to 2.1~LT. Doubling the
data to 4000~LT adds 0.11 and 0.17~LT for $N_{\rm lat}=8$, and 0.23 and 0.30~LT for $N_{\rm lat}=10$. The mean VPTs of C11 and C14 differ by at most 0.15~LT at each training length.

\subsection{One-step error and regularization}
The median one-step validation error decreases by a factor of 6.7 to 10.6
from 250 to 2000~LT, and by less than 20\% from 2000 to 4000~LT. The number of training steps per activation is 2.5
with 250~LT (20\,500 steps for 8192 activations) and 20 with 2000~LT.

\subsection{Long-term behaviour}
All 120 readouts satisfy the stability criterion, 113 satisfy the statistics criterion,
100 satisfy the dynamics criterion and 94 satisfy the three criteria. The Kaplan--Yorke dimension ranges from 4.16 to
4.33. The number of readouts that satisfy the three criteria is 15 of 20 at every training length except 3000~LT, at
which it is 19.

\section{Long-term statistics and closed-loop dynamics}
\label{app:res-longterm}

\subsection{Statistics}
In Fig.~\ref{fig:dec-longterm}, we take every fourth time step, and the joint PDF has
$60\times60$ bins. Modes 9--16 contain $3.6\times10^{-5}$ of the energy of modes 1--16 of the KS equation. For
$N_{\rm lat}=10$, the ratio of the spectrum of the forecasts to that of the KS equation ranges from 0.95 to 1.2 over
modes 1--8. For $N_{\rm lat}=8$, the ratio ranges from 0.69 to 2.15 at modes 5--8. The ratios of the autoencoder agree
with those of the forecasts to within approximately 3\% over modes 1--12, except at mode 12 for $N_{\rm lat}=10$
(approximately 7\%).

In Fig.~\ref{fig:dec-floors}, the autoencoder error is 3 to 15 times the finite-time error for $N_{\rm lat}=8$ and 20.
The median of the distance minus the autoencoder error ranges from $-0.6$ to $+0.3$ finite-time errors. For $N_{\rm lat}=10$, the autoencoder error is within a factor of 2.5 of the finite-time error. The median of
the distance minus the autoencoder error ranges from 0.03 to 0.6 finite-time errors, and the largest value is 1.9. For
$N_{\rm lat}=12$, the distance of the PDF of $u$ exceeds the autoencoder error by up to 4.8 finite-time errors, with a
median of 1.3.

\subsection{Dynamics}
The 95\% ranges of the dynamics criterion are given in Appendix~\ref{app:thresholds}. On average over the 18 selected readouts with
$n=12$ and 13, we obtain $\lambda_1=0.0483$ and 0.0491 for $N_{\rm lat}=8$ and 10, respectively, against 0.0486, and
$D_{\rm KY}=4.23$ and 4.25, against 4.25. The median relative error of the leading exponent over these readouts is
4.8\% and 5.6\%, respectively, and one and two individual readouts, respectively, have a smaller error than the mean. For $N_{\rm lat}=12$ and 20, the mean second exponents of the readouts that satisfy the
stability criterion (all 18 and 17 of 18, respectively) are 0.0125 and 0.0093, which are above the upper limit of
0.0080. The unstable readout with $N_{\rm lat}=20$ has a negative leading exponent; with this readout, the mean
second exponent would move inside the range, and the means of the third and fourth exponents and of $D_{\rm KY}$ outside theirs. For $N_{\rm lat}=12$, the mean fourth exponent, $-0.0183$, is also below the lower
limit of $-0.0131$.

We next consider all the leak rates for $N_{\rm lat}=8$ and 10 (Fig.~\ref{fig:dec-dynamics}b). With $n=8$, 23 of the
104 readouts that satisfy the stability criterion also satisfy the dynamics criterion. With $n=10$, 12 and 13, the
numbers are 87, 87 and 93 out of 108, respectively. The median relative error of the leading exponent decreases from
17\% with $n=8$ to approximately 6\% with $n=10$, 12 and 13. With $n=10$, however, the mean second and fourth exponents
are 0.0108 and $-0.0157$, which are outside their 95\% ranges of $[0.0001,0.0080]$ and $[-0.0131,0.0001]$. Only 4 of
the 108 readouts with $n=10$ have all eight exponents within their ranges. With $n=11$, 12 and 13, the numbers are 22,
29 and 23 out of 108, and with $n=8$, none of the 104 readouts. For comparison, 14 of the 26 windows of the KS equation
from which the ranges are built have all eight exponents within the ranges.

Over the 432 readouts with $n\ge10$, the Spearman correlation of the test VPT with $|D_{\rm KY}-4.25|$ is $-0.13$.
The Spearman correlation of the test VPT with the error of the leading exponent is close to zero over these 432
readouts (Fig.~\ref{fig:dec-dynamics}c), between 0.11 and 0.20 for each number of qubits from 10 to 13, and $-0.26$
over the 72 selected readouts with $n\ge10$ that satisfy the stability criterion. The
mean VPT increases from 2.4 to 4.7~LT as $n$ increases from 10 to 13, whereas the median error of the leading exponent
remains between 6\% and 7\%.

\section{Forecast of the physical field}
\label{app:res-forecast}

\subsection{Forecast}
For the readout of Fig.~\ref{fig:dec-best}, validation selects $\beta_0=10^{-12}$. The test window
is window 19, whose numerical horizon is 8.1~LT, and in which the VPT of the latent state is 4.95~LT. Over the 72 test
windows, the mean VPT of the latent state is 5.55~LT before capping and 5.38~LT after capping at the numerical horizon.
The relative errors of the leading exponent and of $D_{\rm KY}$ of the closed loop are 2.9\% and 0.5\%. The third
exponent, $-0.0027$, lies below the lower limit of its 95\% range, $-0.0015$.

\subsection{Physical and latent VPT}
In test A, we also compute the VPT of the decoded field without the mean imposed.
For each of the 270 selected readouts of C11, C13 and C14, the average of this physical VPT over the 72 test windows
minus that of the latent VPT ranges from $-0.22$ to $+0.04$~LT. With $n=13$, the mean of the physical VPT over the nine
selected readouts is 1.36\% and 0.22\% smaller than that of the latent VPT for $N_{\rm lat}=8$ and 10, respectively. Individual windows differ by up to 5~LT, and the
physical VPT is shorter than the latent VPT in 70\% of the windows. For
the readout of Fig.~\ref{fig:dec-best}, imposing the mean reduces the largest difference in a window from 3.2 to
0.6~LT.

\subsection{Finite sampling}
The washout is exact. At each time step, the probabilities are replaced by the relative
frequencies of a multinomial sample of $10^3$ to $10^7$ measurements, with one realization for each window and number of measurements. The cap of
Sec.~\ref{app:res-training} changes only the exact forecast. With $10^3$ to $10^5$ measurements, the error exceeds
the threshold at the first prediction that employs sampled probabilities in every window; with $10^6$ measurements,
in 39 of the 72 windows. For every number of measurements, none of the four long-term forecasts fulfils conditions (a) and
(b) of the stability criterion (Sec.~\ref{sec:details-longterm}). We do not compute the Lyapunov exponents of the
sampled forecasts.

\end{document}